\documentclass{aa}  
\usepackage{graphicx,media9}
\usepackage{ae,lmodern} 
\usepackage{txfonts}
\usepackage{ulem}
\usepackage[]{xcolor}
\usepackage[colorlinks,allcolors=blue]{hyperref}
\usepackage{lineno}
\usepackage{placeins}
\begin{document} 
\nolinenumbers

\title{FAUST XXXIV. Formaldehyde deuteration in the L1551 protostellar infalling streamer}
\titlerunning{Formaldehyde deuteration in the L1551 protostellar binary system}

\author{C. Codella\inst{1,2} 
\and E. Bianchi\inst{1,2}  
\and L. Podio\inst{1} 
\and C. Ceccarelli\inst{2}  
\and P. Pirlot Jankowiak\inst{3}
\and N. Sakai\inst{3}  
\and C.J. Chandler\inst{4}
\and M. De Simone\inst{5,1}
\and G. Sabatini\inst{1} 
\and T. Sakai\inst{6}   
\and B. Svoboda\inst{4} 
\and A. L\'{o}pez-Sepulcre\inst{2,7}  
\and Z.E. Zhang\inst{3}
\and S. Yamamoto\inst{8}}

\institute{INAF, Osservatorio Astrofisico di Arcetri, Largo E. Fermi 5, I-50125, Firenze, Italy
\and
Univ. Grenoble Alpes, CNRS, IPAG, 38000 Grenoble, France
\and
Star and Planet Formation Laboratory, RIKEN Pioneering Research Institute (PRI), 2-1, Hirosawa, Wako, Saitama 351-0198, Japan
\and
National Radio Astronomy Observatory, PO Box O, Socorro, NM 87801, USA 
\and
European Southern Observatory, Karl-Schwarzschild Str. 2, 85748 Garching bei M\"unchen, Germany
\and
Graduate School of Informatics and Engineering, The University of Electro-Communications, Chofu, Tokyo 182-8585, Japan
\and
Institut de Radioastronomie Millim\'{e}trique, 38406 Saint-Martin d’H\`{e}res, France
\and
SOKENDAI (The Graduate University for Advanced Studies), Shonan Village, Hayama, Kanagawa 240-0193, Japan
}

\date{Received ; accepted }

\abstract{The investigation of deuterium fractionation provides a powerful means of retracing the chemical evolution of matter, from the earliest prestellar phases through the processes that culminate in planet formation.}
{We aim to investigate the H$_{2}$CO deuteration that protostellar systems inherit from their natal environment, with particular emphasis on the role of accretion streamers.}
{As part of the ALMA Large Program Fifty AU STudy of the chemistry in the disk/envelope system of solar-like protostars (FAUST), 
we imaged the L1551 protostellar system, characterised by a prominent accretion streamer (called SE), in the p-H$_{2}$CO(3$_{0,3}$--2$_{0,2}$), HDCO(4$_{1,4}$--3$_{1,3}$),
HDCO(4$_{2,2}$--3$_{2,1}$),
o-D$_{2}$CO(4$_{0,4}$--3$_{0,3}$),
and o-D$_{2}$CO(4$_{2,3}$--3$_{2,2}$) line emission
with a spatial resolution of 50 au.}
{Formaldehyde and its deuterated isotopologues are detected in the rotating hot corinos around the protostellar sources, as well as in the surrounding envelope, and in the SE blue‑shifted accretion streamer delivering material to the binary system. 
The two HDCO transitions indicate excitation temperatures of 144–205 K toward the protostars, and 57$\pm$24 K in the SE streamer.
We estimate the deuterium fractionation in H$_2$CO for the first time in a streamer. More specifically, the inferred [D$_2$CO]/[HDCO] ratio, which minimises potential opacity effects, lies in the range of $52-73\%$, and is consistent with the values found in the hot corinos of the L1551 protobinary system  ([D$_2$CO]/[HDCO] $\sim17-67\%$). Moreover, these [D$_2$CO]/[HDCO] values are in agreement with those  previously measured towards Class 0 hot corinos and outflow cavities, and in one Class I protoplanetary disk. 
}
{The consistency of the [D$_2$CO]/[HDCO] abundance ratio in the hot corinos and streamer of L1551, as well as in other protostellar regions, supports the inheritance of formaldehyde deuteration from the prestellar stage, with no or little reprocessing through the protostellar and disk stages.
The  observed [D$_2$CO]/[HDCO] in L1551 likely arises from desorption of grain-mantles formed during the prestellar stage, either through thermal desorption in hot corinos and in the inner portion of the SE streamer, and/or through dust sputtering associated with mild shocks along the accretion streamer. 
} 



\maketitle

\section{Introduction} \label{sec:intro}

The Solar System originated from a cold, dense prestellar core that, through the intertwined processes of gravitational collapse and accretion, evolved into a low‑mass star surrounded by its planetary system. In this framework, tracing the temporal evolution of molecular complexity within star‑forming regions is crucial for advancing our understanding of the chemical evolution from the earliest stages of core collapse to the emergence of planetary systems.
 More specifically, sampling the chemical complexity is critical to determine whether the molecular inventory established during the prestellar phase is at least partially inherited by the following stages \citep[e.g.][and references therein]{Ceccarelli2023}: protostars ($\sim$ 10$^{4}$--10$^{5}$ yr), and  protoplanetary disks ($\geq$ 10$^{5}$ yr).

Deuterated molecular species are excellent tracers of the chemical evolution. 
The cold ($\leq$ 10 K), and dense ($\geq$ 10$^{5}$ cm$^{-3}$) prestellar cores, where CO is depleted, are environments favouring a striking enrichment
of the [D]/[H] ratio in molecular species such as e,g, water, methanol, and formaldehyde \citep[e.g.][and references therein]{Roberts2003, Ceccarelli2007, Chacon2019, Kulterer2026, Scibelli2025} by several orders of magnitude with respect the elemental abundance
\citep[2.5 $\times$ 10$^{-5}$, e.g.][]{Cooke2018}.
The still debated question is if the deuterium fractionation measured at the prestellar stage is then mainly inherited by the protostellar phase \citep[e.g.][and references therein]{Caselli2012, Ceccarelli2014}. 

In the last decade, thanks to the advent of the Atacama Large Millimeter/submillimeter Array (ALMA), the question of chemical inheritance has been investigated via several observations of emission due to singly and doubly deuterated formaldehyde towards protostellar and protoplanetary systems \citep{Persson2018, Manigand2020, Evans2023, Chahine2024, Podio2024, Mercimek2025}. The [D]/[H] ratios derived from the [HDCO]/[H$_2$CO] and [D$_2$CO]/[H$_2$CO] abundance ratios, although based on limited statistics, reinforce the hypothesis that deuterated H$_2$CO is mainly synthesised during the cold prestellar phase and later inherited by the emerging protostar, a scenario that is also supported 
by studies of water deuteration (e.g. [HDO]/[H$_2$O] and [D$_2$O]/[H$_2$O]), see \citet{Parise2005}, 
\citet{Coutens2013}, \citet{Taquet2013}, \citet{Furuya2017}, and \citet{Jensen2019}.

Interestingly, \citet{Podio2024} in their investigation of the protoplanetary disk IRS63 concluded that D$_2$CO detected in the disk is released into the gas phase in the accretion shock generated by the accretion streamer 
feeding the disk. Their findings are in agreement with the mounting picture that streamers are crucial in establishing the initial conditions for planet formation, as they can alter the physical and chemical properties of the disk \citep[e.g.][]{Pineda2020, Pineda2023, Garufi2022, Murillo2022, Valdivia2022,  ValdiviaMena2023, Bianchi2023, Hsieh2023, Codella2024, Calcino2025, Gieser2025}. 
In this context, investigations of deuterated molecules in accretion streamers could provide a tool for assessing whether, and to what extent, the material on large scales funneled by the streamers affect the molecular inventory of disks at the epoch when planets start to assemble. In this study, we present the first analysis of deuterated isotopologues of H$_2$CO in the streamer accreting onto the Class I protobinary system L1551 IRS5.

\section{The L1551 protostellar binary system} \label{sec:target}

L1551 IRS5, regarded as a prototypical Class I source, exhibits FU Ori-like characteristics \citep{Connelley2018}, at an estimated distance of approximately 145 pc \citep{Galli2019}. The most recent measurement of the bolometric luminosity L$_{\rm bol}$ is $\simeq$ 29 L$_{\rm \odot}$, according to \citet{Green2013}, and adopting the revised distance by \citet{Galli2019}.
L1551 IRS5 is a binary system located in the Taurus star-forming region \citep[e.g.][]{Strom1976,Loomis2017}. The two protostars of the L1551 IRS5 system, one located to the north (labelled N) and the other to the south (labelled S), are separated by a projected distance of $\sim$ 50 au \citep[e.g.][]{Bieging1985,Lim2016}, and have a total mass of $\sim$ 1 M$_{\rm \odot}$ \citep[e.g.][]{Garnica2024}, the N protostar ($\sim$ 0.8 M$_{\rm \odot}$) being more massive than S
\citep{Liseau2005}. 

The L1551 IRS5 region has been
extensively investigated, revealing jets \citep{Rodriguez2003}, outflow cavities \citep[e.g.][]{Sabatini2025,Duran2025}, and 
hot-corinos \citep{Bianchi2020,Cruz2025}.
Each protostar is associated with a disk  \citep{Cruz2019,Cruz2025} with masses of 0.004 M$_{\rm \odot}$, and 0.002 M$_{\rm \odot}$ for
N, and S, respectively \citep{Duran2025}.
In turn, the N and S protostars are surrounded by a circumbinary disk with a radius of
$\sim$ 140 au and a mass of 0.18 M$_{\rm \odot}$ \citep[see also][]{Cruz2019,Takakuwa2004,Kospal2021}.
In a recent study, \citet{Kang2026} analysed the L1551 IRS5 region using multiple molecular species examining kinematics across various components of the system, such as the hot corinos, and discovered an extended ($\geq$ 600 au) accretion streamer along the South-East direction, channeling material into the protostellar system.

These findings establish L1551 IRS5 as an ideal laboratory for investigating H$_2$CO deuteration within an infalling streamer, enabling direct comparison with values observed in the inner protostellar region. 

\begin{figure*}[h]
\begin{center}
\includegraphics[angle=0,scale=0.7]{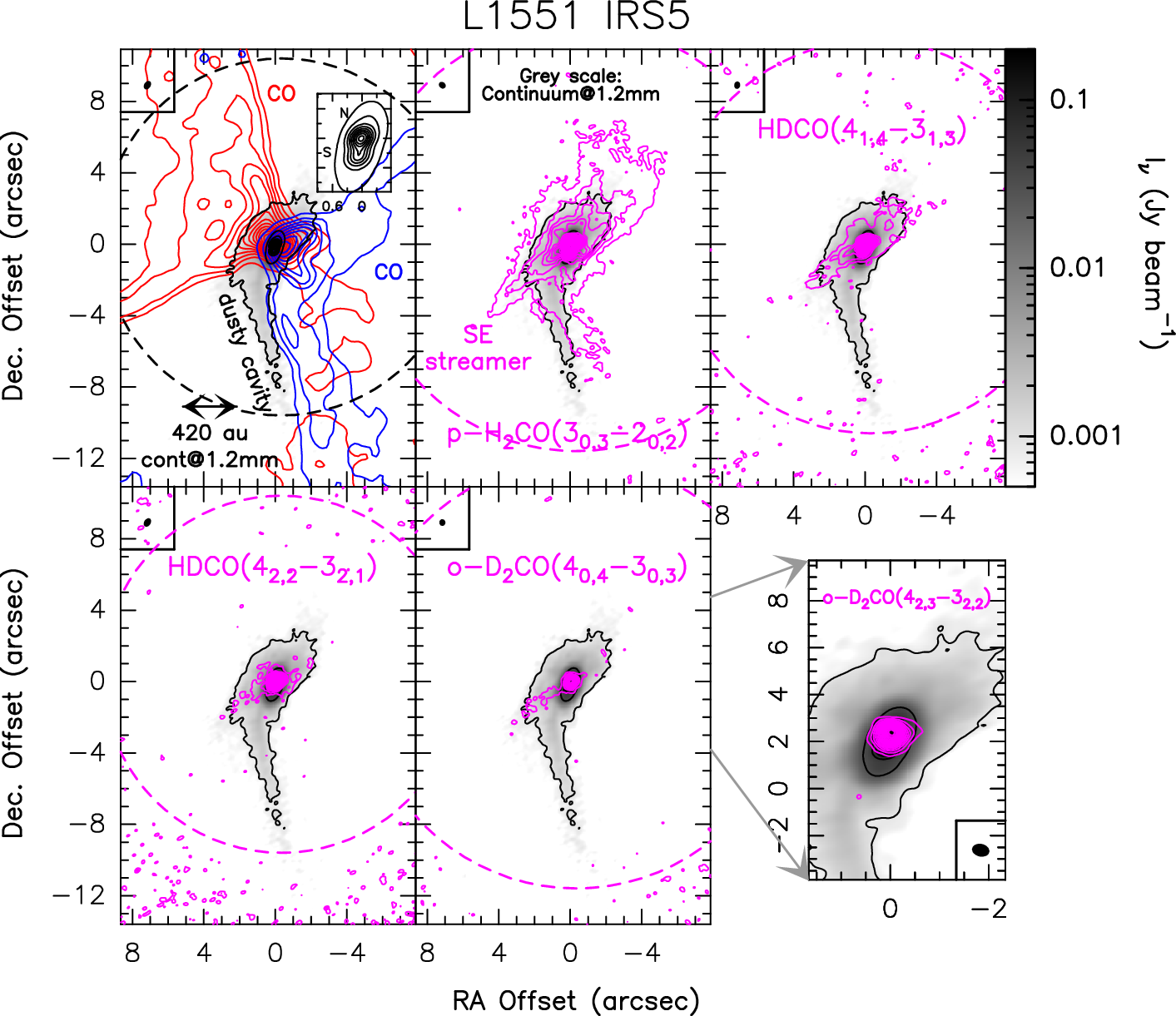}
 \caption{The L1157 IRS5 protostellar system as traced by 
Setup2 continuum emission (Upper-Left panel), from \citet{Sabatini2025}. The small inset is for the zoom 
of the inner 150 au to show the positions of the N and S protostars of the L1157 IRS5 binary system. In addition, CO(2--1) red- and blue-shifted images (2016.1.00209.S; PI: Takami M.) are drawn to outline as a reference the molecular outflow and its cavities (red and blue contours). 
 For CO, first contours and steps correspond to 5$\sigma$ (200 mJy km s$^{-1}$ beam$^{-1}$), and 10$\sigma$, respectively. Angular offsets refer to the coordinates of the continuum peak associated with the IRS5-N protostar: $\alpha_{\rm J2000}$ = 04$^{\rm h}$\,31$^{\rm m}$\,34$\fs$16, $\delta_{\rm J2000}$ = +18$\degr$\,08$\arcmin$\,04$\farcs$62. The continuum map is compared in the rest of the panels with the velocity-integrated intensity map (moment 0, magenta contours) of p-H$_{2}$CO(3$_{0,3}$--2$_{0,2}$) (Upper-Middle), HDCO(4$_{1,4}$--3$_{1,3}$) (Upper-Right),
HDCO(4$_{2,2}$--3$_{2,1}$) (Lower-Left),
o-D$_{2}$CO(4$_{0,4}$--3$_{0,3}$) (Lower-Middle),
and o-D$_{2}$CO(4$_{2,3}$--3$_{2,2}$) (Lower-Right).
The p-H$_{2}$CO(3$_{0,3}$--2$_{0,2}$) emission is 
integrated from +2.0 to +11.2 km s$^{-1}$.
The HDCO emission is integrated from +2.5 to +11.9 km s$^{-1}$ (4$_{1,4}$--3$_{1,3}$), and from +2.6 to +11.0 km s$^{-1}$ (4$_{2,2}$--3$_{2,1}$).
The o-D$_{2}$CO emission is integrated from +3.9 to +10.7 km s$^{-1}$ (4$_{0,4}$--3$_{0,3}$), and from +5.8 to +11.4 km s$^{-1}$ (4$_{2,3}$--3$_{2,2}$).
First contour of the continuum image start from 3$\sigma$ (0.9 mJy beam$^{-1}$) with intervals of 100$\sigma$. 
First contours and steps of the p-H$_{2}$CO, HDCO, and o-D$_{2}$CO maps correspond to 3$\sigma$.
The 3$\sigma$ value is: 24 mJy km s$^{-1}$ beam$^{-1}$
(p-H$_{2}$CO 3$_{0,3}$--2$_{0,2}$), 
21 mJy km s$^{-1}$ beam$^{-1}$ 
(HDCO 4$_{1,4}$--3$_{1,3}$),
18 mJy km s$^{-1}$ beam$^{-1}$
(HDCO 4$_{2,2}$--3$_{2,1}$), 
18 mJy km s$^{-1}$ beam$^{-1}$
(o-D$_{2}$CO 4$_{0,4}$--3$_{0,3}$), and
15 mJy km s$^{-1}$ beam$^{-1}$
(o-D$_{2}$CO 4$_{2,3}$--3$_{2,2}$).
Labels indicate the dusty cavity traced by the continuum emission \citep[black,][]{Sabatini2025}, and the SE streamer (magenta), clearly delineated in Figure \ref{fig:streamer}.
The dashed circles delineate the FWHM Field of View of the ALMA image, while the synthesised beams are represented by black filled ellipses drawn in the corners of the panels (see Tab. \ref{tab:lines}). Note that the o-D$_{2}$CO(4$_{2,3}$ -- 3$_{2,2}$) emission 
 \citep[associated with hot-corino chemistry][]{Bianchi2020} is plausibly contaminated by: CH$_3$OCHO(19$_{12,7}$ -- 18$_{12,6}$) A (233655.342 MHz), and E (233649.88 MHz) E, and 
CH$_3$CH$_2$CN(26$_{4,23}$ -- 25$_{4,22}$), at
233654.02 MHz (see text, and Fig. \ref{fig:spectra}).} \label{fig:mom0}
\end{center}
\end{figure*}

\section{Observations} \label{sec:obs}

The L1551 protostellar system was observed with ALMA (both the 12 m and 7 m arrays) Band 6 between 2018 October, and 2019 August (FAUST Large Program 2018.1.01205.L). Different configurations of the 12 m array (C1--C4), have been adopted, using from 47 to 51 antennas. 
The observations were centered at $\alpha_{\rm J2000}$ = 04$^{\rm h}$\,31$^{\rm m}$\,34$\fs$14, $\delta_{\rm J2000}$ = +18$\degr$\,08$\arcmin$\,05$\farcs$10. 
We observed two frequency ranges (i) 214.0--219.0\,GHz and 229.0--234.0\,GHz (Setup 1), and (ii) 242.5--247.5\,GHz and 257.2--262.5\,GHz (Setup 2). In this context, we report here (i)
the p-H$_{2}$CO 3$_{0,3}$--2$_{0,2}$ line, (ii) two HDCO lines due to the 4$_{1,4}$ -- 3$_{1,3}$, and 4$_{2,2}$ -- 3$_{2,1}$ transitions, and (ii) two o-D$_{2}$CO lines due to the 4$_{0,4}$ -- 3$_{0,3}$ and 4$_{2,3}$ -- 3$_{2,2}$ transitions.
The frequencies as well as the spectroscopic parameters of
the HDCO and o-D$_{2}$CO are reported in Tab. \ref{tab:lines}.
The baselines were between 15\,m ($B_{\rm min}$) and 1400\,m ($B_{\rm max}$). The maximum recoverable scale ($\theta_{\rm MRS}$\,$\sim$\,$0.6\,\lambda\,B_{\rm min}^{-1}$) is $\sim\,$48$\arcsec$--56$\arcsec$.
The HDCO, and  o-D$_{2}$CO lines have been sampled by spectral windows with a frequency resolution of from 122\,kHz to 980\,kHz, corresponding to 0.14--1.19 km\,s$^{-1}$, depending on the line frequency (see Tab. \ref{tab:lines}).
For each of the Setup1 and Setup2 a spectral window 
with a 1.9 GHz bandwidth has been used for additional continuum bandwidths \citep{Sabatini2025}.

The flux was calibrated using the quasars J0510+1800, J0440+1437, and J0423-0120, reaching an absolute flux calibration uncertainty of 10\%. The data were self-calibrated 
using line-free continuum channels. The ALMA calibration pipeline within \textsc{CASA 5.6.1} \citep{McMullin2007} was used and we included an additional calibration routine to correct for $T_{\rm sys}$ issues and spectral data normalization\footnote{https://help.almascience.org/kb/articles/what-errors-could-originate-from-the-correlator-spectral-normalization-and-tsys-calibration; Chandler et al. (in preparation)}. The resulting continuum-subtracted line-cube were cleaned with a Briggs robust parameter of 0.5. 
The typical synthesised beam is 0$\farcs$4$\times$0$\farcs$3,
while the typical root mean square (r.m.s.) noise (after primary-beam correction) is $\sim$\,1.8--4.5\,mJy beam$^{-1}$ (see Tab. \ref{tab:lines}). Self-calibration improved the dynamic range of the continuum images by factors up to 10, depending on the dataset.
The data analysis was performed using the \textsc{IRAM-GILDAS}\footnote{http://www.iram.fr/IRAMFR/GILDAS} package.

While a detailed analysis of the continuum emission has been already reported by \citet{Sabatini2025}, and \citet{Duran2025}, the spatial arrangement of the protostellar sources serves as a key diagnostic for identifying the origin of the formaldehyde emission discussed in the following sections. Figure \ref{fig:mom0} presents the L1551 IRS5 region as captured through observations of dust continuum emission at a wavelength of 1.2 mm (Setup 2). Note the elongated southern structure that corresponds to the edge of the outflow cavity. The small inset is for the zoom 
of the inner 150 au to show the positions of the N and S protostars of the L1157 IRS5 binary system. Angular offsets refer to the coordinates of the continuum peak associated with the IRS5-N protostar: $\alpha_{\rm J2000}$ = 04$^{\rm h}$\,31$^{\rm m}$\,34$\fs$16, $\delta_{\rm J2000}$ = +18$\degr$\,08$\arcmin$\,04$\farcs$62. 

\begin{table*}
 \caption{Molecular lines observed using ALMA towards the L1551 
protostellar system.} 
\label{tab:lines}
     \begin{tabular}{lclccccccc}
        \hline
Species & Transition $^{a}$& $\nu$ $^{a}$ &   $E_{\rm up}$ $^{a}$ & $S\mu^2$ $^{a}$ & rms  & ${\delta} V$  & Beam size & Beam PA & FoV\\ 
& & (MHz)&(K) & (D$^{2}$) &  (mJy beam$\rm ^{-1}$) & (km s$^{-1}$) & ($\arcsec \times \arcsec$) & ($\rm ^{\circ})$ & $(\arcsec$)  \\
\hline
p-H$_{2}$CO &  3$_{0,3}$ -- 2$_{0,2}$ & 218222.2 & 21 &16 & 2.4 & 0.17 & 0.40 $\times$ 0.35 & +40 & 24 \\
HDCO & 4$_{1,4}$ -- 3$_{1,3}$ & 246924.6 & 38 & 20 & 2.0 & 1.19 & 0.42 $\times$ 0.33 & --58 & 21 \\
HDCO & 4$_{2,2}$ -- 3$_{2,1}$ & 259034.9 & 63 & 16 & 5.0 & 0.14 & 0.40 $\times$ 0.32  & --58 & 20\\
o-D$_{2}$CO &  4$_{0,4}$ -- 3$_{0,3}$ & 231410.2 & 28 & 43 & 4.0 & 0.16 & 0.38 $\times$ 0.33 & +40 & 23 \\
o-D$_{2}$CO &  4$_{2,3}$ -- 3$_{2,2}$ & 233650.4 & 50 &33 & 2.0 & 0.63 & 0.37 $\times$ 0.32 & +41 & 23 \\
        \hline
      \end{tabular}
      
  Notes: For each line datacube (p-H$_{2}$CO, HDCO, and o-D$_{2}$CO), spectral resolution (d$V$), r.m.s. per channel, Field of View (FWHM), and synthesised beam are reported. $^a$ Spectroscopic parameters (line frequency, $\nu_{\rm 0}$, upper level energy, $E_{\rm up}$, and line strength, $S\mu^2$, are from \citet{Muller2017} for H$_2$CO, from \cite{Bocquet1999} for both HDCO and D$_2$CO, and retrieved from the Cologne Database for Molecular Spectroscopy (CDMS) database \citep{Muller2005,Endres2016}. 
\\   
    \end{table*}

\section{Results} \label{sec:results}

\begin{figure*}
\begin{center}
\includegraphics[angle=0,scale=0.8]{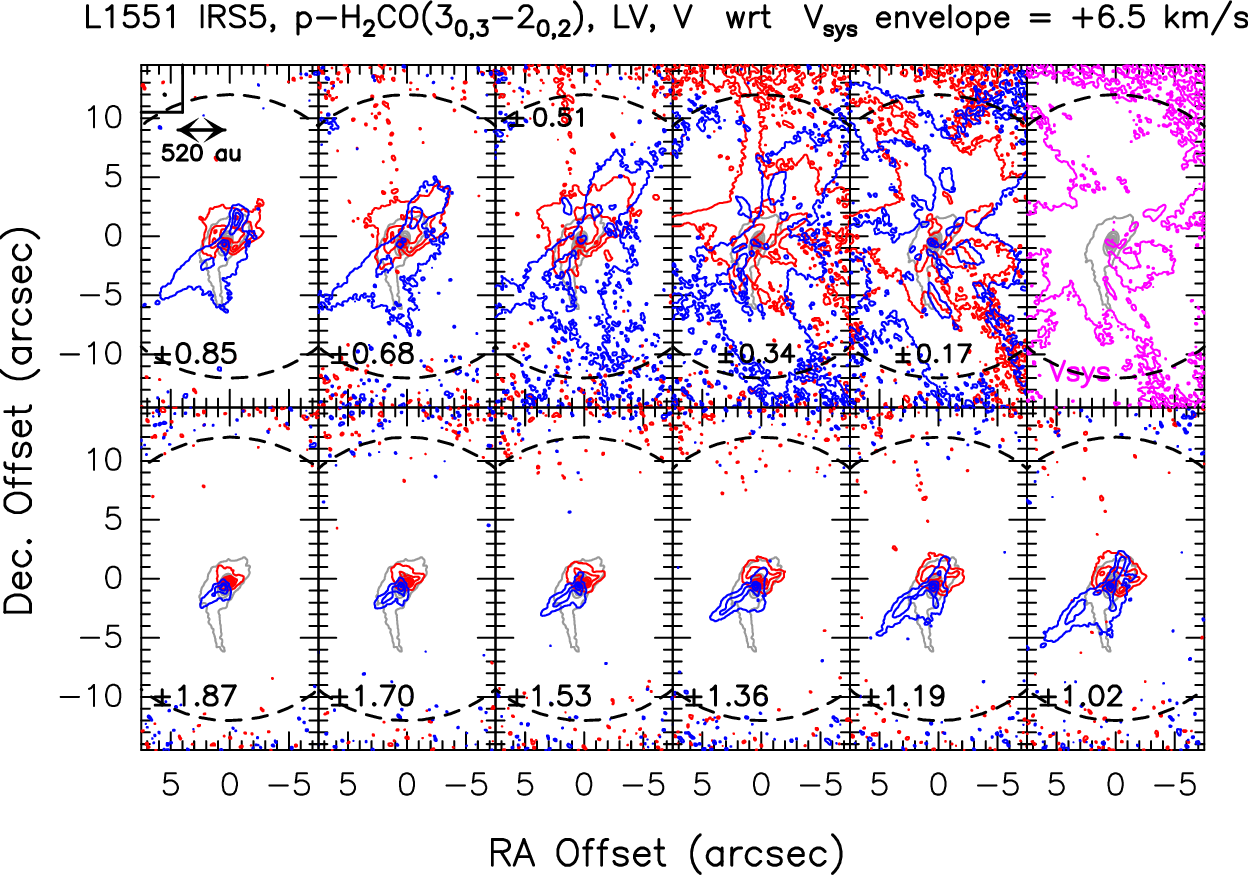}
 \caption{Kinematics of the L1551 IRS5 binary system as imaged
 by the low-velocity to to reveal large scale structures) p-H$_{2}$CO(3$_{0,3}$--2$_{0,2}$) line ($E_{\rm up}$ = 21 K). The red- and blue-shifted p-H$_{2}$CO emissions shown in the velocity channel maps are overlaid on the continuum emission (black contours, see Fig. \ref{fig:mom0}). 
 Angular offsets refer to the coordinates of the continuum peak associated with the IRS5-N protostar: $\alpha_{\rm J2000}$ = 04$^{\rm h}$\,31$^{\rm m}$\,34$\fs$16, $\delta_{\rm J2000}$ = +18$\degr$\,08$\arcmin$\,04$\farcs$62. First contours and steps correspond to 3$\sigma$ (7.2 mJy km s$^{-1}$ beam$^{-1}$), and 15$\sigma$, respectively. The synthesised beam (drawn in the Left panel) is 0$\farcs$40 $\times$ 0$\farcs$35 (PA = +40$\degr$). Low-velocity blue- and red-shifted emission is integrated over a velocity interval of 0.17 km s$^{-1}$ switched by the value given in each panel with respect to the systemic velocity of the protostellar envelope 
 \citep[+6.5 km s$^{-1}$,][magenta contours]{Duran2025}. The dashed circles delineate the FWHM Field of View of the ALMA image.}
 \label{fig:h2co-channel}
\end{center}
\end{figure*}

\begin{figure}
\begin{center}
\includegraphics[angle=0,scale=0.4]{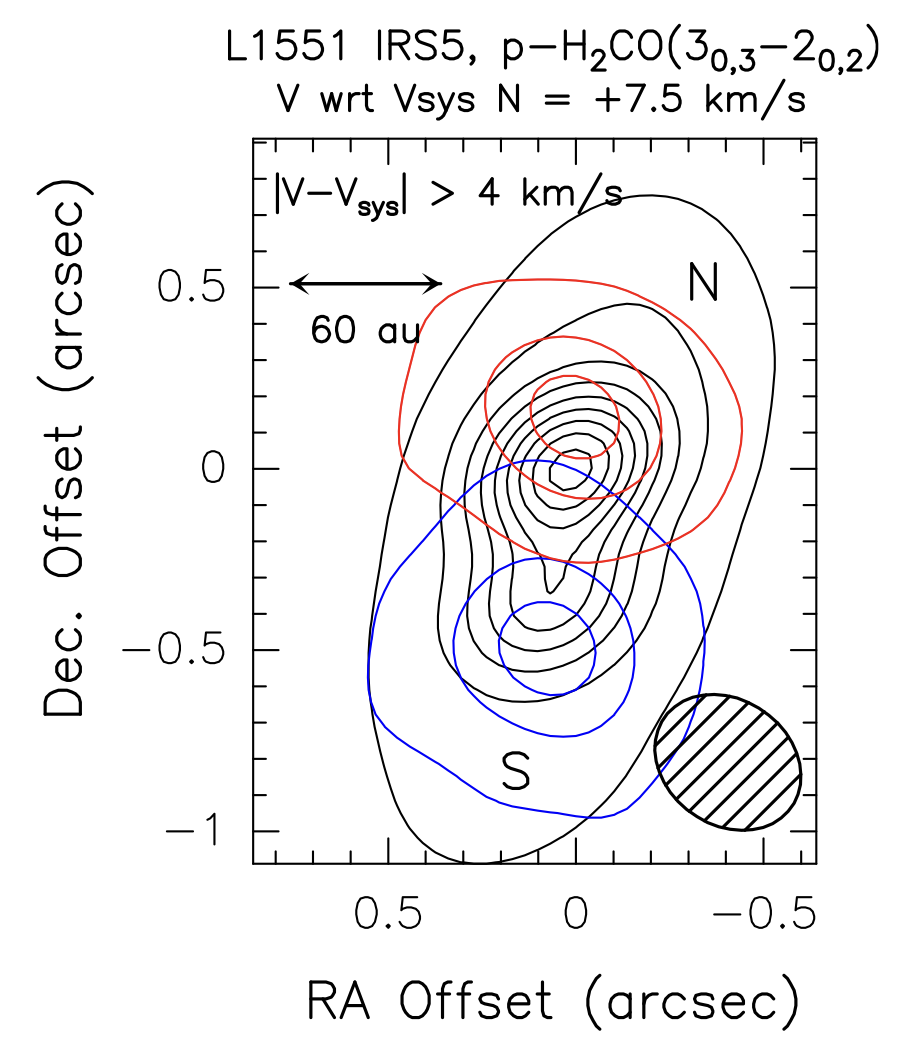}
 \caption{Kinematics of the L1551 IRS5 binary system as imaged
 by the high-velocity p-H$_{2}$CO(3$_{0,3}$--2$_{0,2}$) emission ($E_{\rm up}$ = 21 K) to reveal small-scale scale structures
 around the S+N binary system. The red‑ and blue‑shifted p‑H$_{2}$CO emission features trace gas at velocities exceeding $\pm$ 4 km s$^{-1}$ relative to the systemic velocity of the N protostar \citep[+7.5 km s$^{-1}$,][]{Bianchi2020,Cruz2025}.
 Angular offsets refer to the coordinates of the continuum peak associated with the IRS5-N protostar: $\alpha_{\rm J2000}$ = 04$^{\rm h}$\,31$^{\rm m}$\,34$\fs$16, $\delta_{\rm J2000}$ = +18$\degr$\,08$\arcmin$\,04$\farcs$62. First contours and steps correspond to 3$\sigma$ (7.2 mJy km s$^{-1}$ beam$^{-1}$), and 15$\sigma$, respectively. The synthesised beam is 0$\farcs$40 $\times$ 0$\farcs$35 (PA = +40$\degr$).
 }
 \label{fig:h2co-HV}
\end{center}
\end{figure}

\subsection{Large-scale line emission}
\label{sec:large}

Figure \ref{fig:mom0} compares the continuum emission (grey scale) with the velocity-integrated intensity map (moment 0, magenta contours) of p-H$_{2}$CO(3$_{0,3}$--2$_{0,2}$), HDCO(4$_{1,4}$--3$_{1,3}$),
HDCO(4$_{2,2}$--3$_{2,1}$), o-D$_{2}$CO(4$_{0,4}$--3$_{0,3}$), and o-D$_{2}$CO(4$_{2,3}$--3$_{2,2}$). 
The p-H$_{2}$CO emission peaks in intensity at the location of the binary protostellar system N+S, and it shows also extended emission components. This broader distribution is associated with several structures: the encompassing protostellar envelope that extends over spatial scales of $\sim$ 400-500 au, and the outflow cavities carved by protostellar activity. More importantly, in the context of the present project,
p-H$_{2}$CO reveals the accretion streamer 
detected in SO by \citet{Kang2026}, see their Fig. B.1, that funnels material toward the L1551 IRS5 system from the southeast (hereafter called SE streamer).
Note that the SE streamer has not been previously detected in H$_{2}$CO.
However, the study of the envelope and outflow cavities observed in H$_{2}$CO is beyond the scope of this paper and will be presented in a forthcoming publication.
Here H$_{2}$CO emission is used as
reference to derive its deuteration
level.

The emission of HDCO and the low-excitation ($E_{\rm up}$ = 28 K) o-D$_{2}$CO mirrors the spatial distribution of p-H$_{2}$CO, with a clear peak close to the protostars. Both HDCO transitions also exhibit emission from the surrounding 
protostellar envelope and, most significantly, from the SE streamer. Only the high-excitation ($E_{\rm up}$ = 50 K) o-D$_{2}$CO(4$_{2,3}$--3$_{2,2}$) line is observed only towards the binary system.

\begin{figure*}
\begin{center}
\includegraphics[angle=0,scale=0.6]{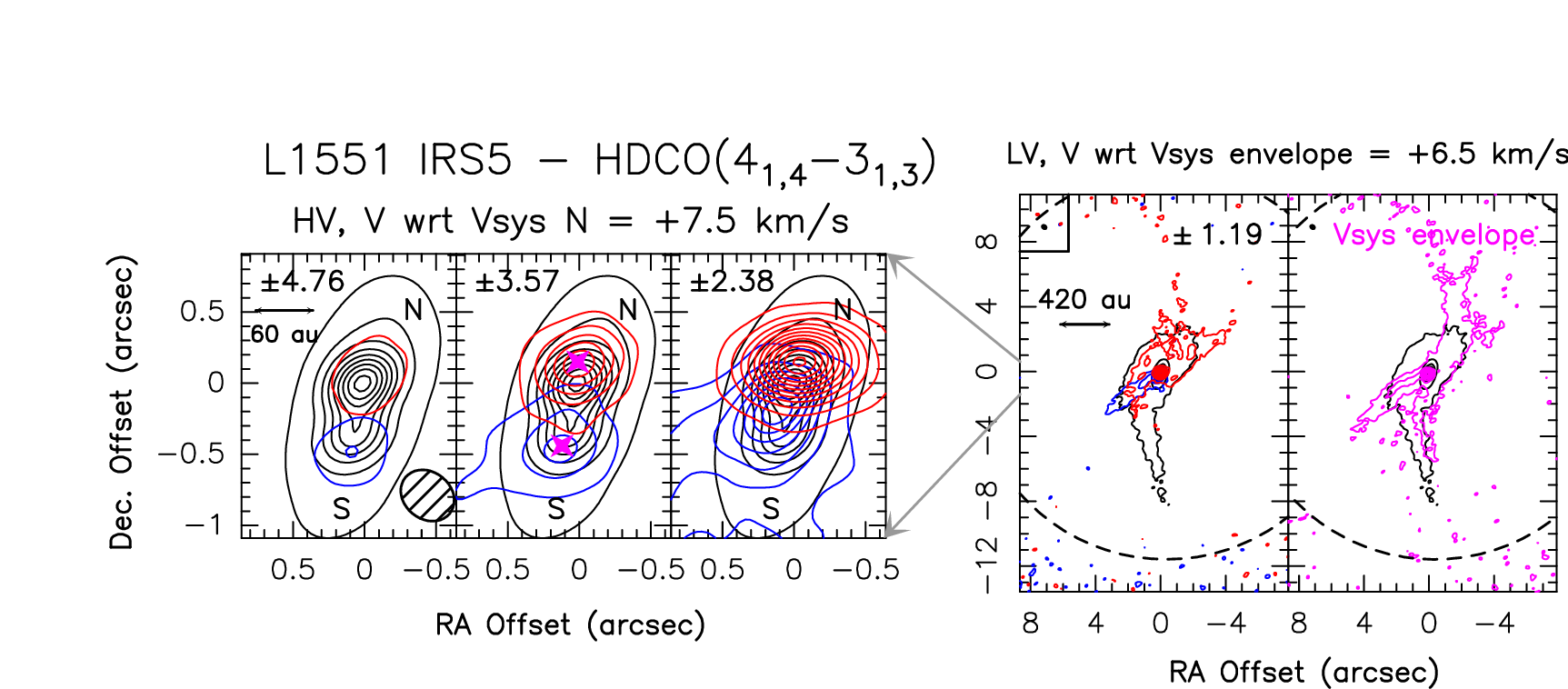}
 \caption{Kinematics of the L1551 IRS5 binary system as imaged
 by the HDCO(4$_{1,4}$--3$_{1,3}$) emission ($E_{\rm up}$ = 38 K). The red- and blue-shifted HDCO emissions shown in the velocity channel maps are overlaid on the continuum emission (black contours, see Fig. \ref{fig:mom0}). First contours and steps correspond to 3$\sigma$ (6 mJy km s$^{-1}$ beam$^{-1}$), and 5$\sigma$, respectively. The synthesised beam (drawn in the Left panel) is 0$\farcs$42 $\times$ 0$\farcs$33 (PA = --58$\degr$). Angular offsets refer to the coordinates of the continuum peak associated with the IRS5-N protostar: $\alpha_{\rm J2000}$ = 04$^{\rm h}$\,31$^{\rm m}$\,34$\fs$16, $\delta_{\rm J2000}$ = +18$\degr$\,08$\arcmin$\,04$\farcs$62. {\it Large spatial scale ($\sim$ 500 au; Right panels):} Low-velocity blue- and red-shifted emission is integrated over a velocity interval of 1.19 km s$^{-1}$ switched by the value given in the upper-left corner with respect to the systemic velocity of the protostellar envelope 
 \citep[+6.5 km s$^{-1}$,][magenta contours]{Duran2025}. The dashed circles delineate the FWHM Field of View of the ALMA image. {\it Small spatial scale ($\sim$ 50 au; Left panels):} Zoom-in of the inner IRS5 region associated with the N and S protostars. In this case, the systemic velocity is shifted with respect to the systemic velocity of the N protostar \citep[+6.5 km s$^{-1}$,][]{Bianchi2020}. The two magenta crosses point to the position
(labelled HV Blue Inner and HV Red Inner, see Table 2) where the p-H$_{2}$CO, HDCO, and o-D$_{2}$CO spectra have been extracted to measure deuteration (Fig. \ref{fig:spectra}).}
 \label{fig:hdco38-channel}
\end{center}
\end{figure*}

\begin{figure*}
\begin{center}
\includegraphics[angle=0,scale=0.65]{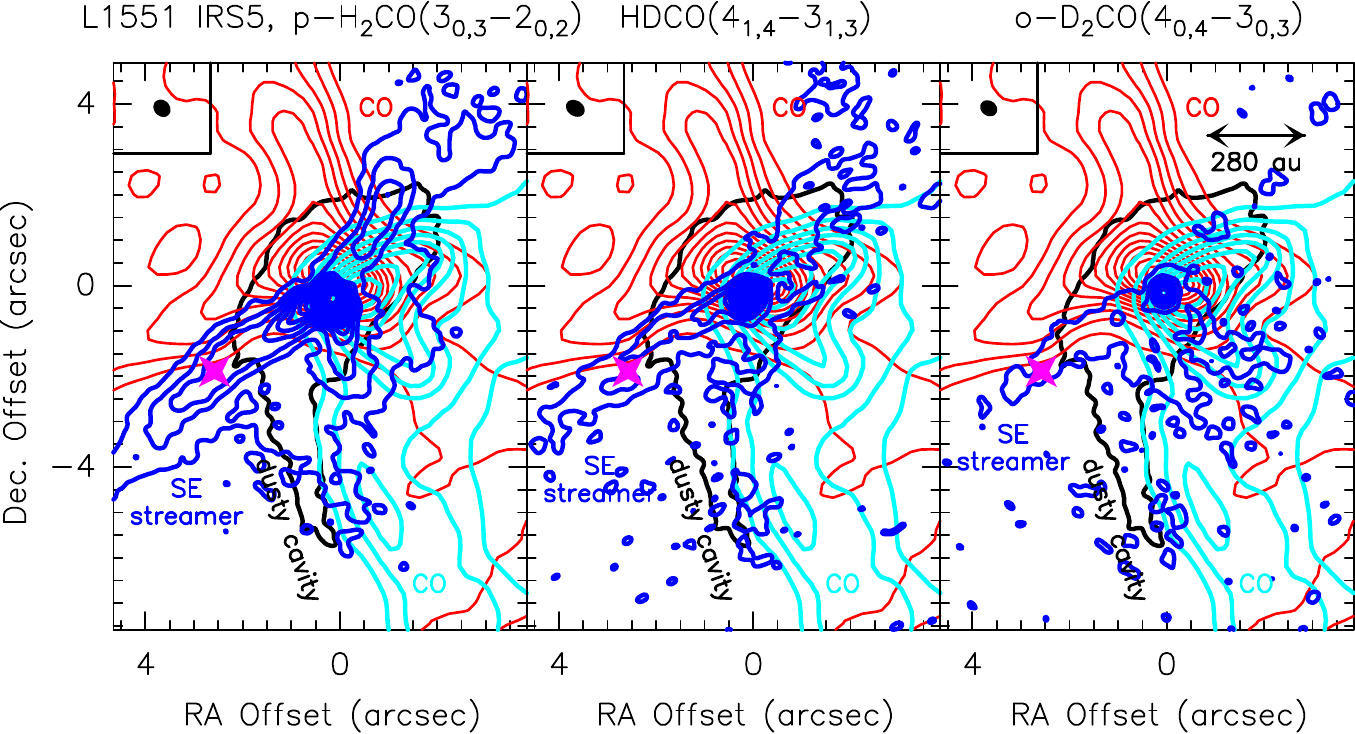}
 \caption{Imaging of the blue-shifted SE streamer (see text) accreting onto the L1551 IRS5 N+S binary system as imaged in p-H$_{2}$CO(3$_{0,3}$--2$_{0,2}$) (Left panel), HDCO(4$_{1,4}$--3$_{1,3}$) (Middle), and 
o-D$_{2}$CO(4$_{0,4}$--3$_{0,3}$) (Right).
 The three images have been obtained by integrating the emission in the blue-shifted velocity range reported in Table \ref{tab:spectralfit} (3.5--5.8 km s$^{-1}$). The systemic velocity on the envelope scale (see text) is +6.5 km s$^{-1}$ \citep{Duran2025}.
 The molecular line maps, shown as blue tick contours, are overlaid on the continuum emission, which is delineated by the black contour marking the region detected in continuum (see Fig. \ref{fig:mom0}). In addition, CO(2--1) red- and blue-shifted images (2016.1.00209.S; PI: Takami M.) are drawn to outline as a reference the molecular outflow and its cavities (red and pale blue contours). Angular offsets refer to the coordinates of the continuum peak associated with the IRS5-N protostar: $\alpha_{\rm J2000}$ = 04$^{\rm h}$\,31$^{\rm m}$\,34$\fs$16, $\delta_{\rm J2000}$ = +18$\degr$\,08$\arcmin$\,04$\farcs$62. 
 For CO, first contours and steps correspond to 5$\sigma$ (200 mJy km s$^{-1}$ beam$^{-1}$), and 10$\sigma$, respectively.
 The synthesised beams, drawn in the Upper-Left corners, are reported in Table \ref{tab:lines}.
First contours and steps correspond to 3$\sigma$, and 5$\sigma$, respectively. The 3$\sigma$ value is 9 mJy km s$^{-1}$ beam$^{-1}$ (p-H$_{2}$CO, HDCO), and 6 km s$^{-1}$ beam$^{-1}$ (o-D$_{2}$CO).
The magenta crosses point to the position
(labelled SE streamer, see Table 2) where the p-H$_{2}$CO, HDCO, and o-D$_{2}$CO spectra have been extracted
to measure deuteration (see Fig. \ref{fig:spectra}).}
 \label{fig:streamer}
\end{center}
\end{figure*}

Additional information is provided by kinematics. 
The p-H$_{2}$CO(3$_{0,3}$--2$_{0,2}$) channel maps (superimposed on the continuum) in Figure \ref{fig:h2co-channel} trace the large‑scale (beyond 400 au) emission at velocities red‑ and blue‑shifted by up to 
$\sim$ 2 km s$^{-1}$ relative to the envelope’s systemic velocity, here taken as +6.5 km s$^{-1}$ following \citet{Duran2025}, who derived this value from C$^{18}$O(2--1) observations obtained with FAUST.
As illustrated in Figure \ref{fig:h2co-channel}, the SE molecular streamer is blue-shifted, consistently with the SO maps from \citet{Kang2026}.
The kinematics of the SE streamer is confirmed also by HDCO(4$_{1,4}$–3$_{1,3}$) as illustrated in the right panels of Figure \ref{fig:hdco38-channel}.
Note that p-H$_2$CO and HDCO also reveal an elongated blue-shifted structure toward the NW, potentially tracing a second streamer. However, because this feature spatially overlaps with the blue-shifted outflow cavity, where low-velocity emission from both rotating cavity walls and accretion streamers may contribute, we conservatively restricted the deuteration analysis to the SE streamer to avoid contamination from multiple kinematic components.
Building on the results shown in Fig. \ref{fig:hdco38-channel}, we present in Fig. \ref{fig:streamer} the comparison between the p-H$_{2}$CO(3$_{0,3}$–2$_{0,2}$) emission, HDCO(4$_{1,4}$–3$_{1,3}$), and o-D$_{2}$CO(4$_{0,4}$–3$_{0,3}$), all integrated over a common (blue-shifted) velocity interval of $\simeq$ +4,+6 km s$^{-1}$.
Also in this case formaldehyde and its deuterated isotoplogues are well consistent, being emitted from the same region. It is important to note that the blue-shifted streamer remains unaffected by the cavity created by the outflow motions (drawn in pale blue and red contours in Fig. \ref{fig:streamer}), which are red-shifted in that region. In other words, Fig. \ref{fig:streamer} highlights the velocity range within which formaldehyde deuteration can be measured in the streamer (see Sect. \ref{sec:deuteration}). Specifically, a representative location, marked by the magenta cross in Fig. \ref{fig:streamer}, positioned at (+2$\farcs$65, -1$\farcs$86) relative to protostar N ($\alpha_{\rm J2000}$ = 04$^{\rm h}$\,31$^{\rm m}$\,34$\fs$16, $\delta_{\rm J2000}$ = +18$\degr$\,08$\arcmin$\,04$\farcs$62), has been selected for this purpose.

\subsection{Small-scale line emission}
\label{sec:small}

Zooming-in draws attention to the inner 100 au around the S+N protostellar system. Figure \ref{fig:h2co-HV} displays
the L1551 IRS5 binary system as imaged using the p-H$_{2}$CO(3$_{0,3}$--2$_{0,2}$) transition emitting 
at high-velocities, i.e. at velocities exceeding $\pm$ 4 km s$^{-1}$ relative to the systemic velocity. 
As shown by \citep{Bianchi2020} and \citep{Cruz2025} the reference velocity to investigate 
the kinematics of the inner IRS5 region is the systemic velocity of
the N protostar, +7.5 km s$^{-1}$. 
The emission is compact with a red-shifted (spatially unresolved, i.e. $\leq$ 50 au) clump north of the N protostar, and a blue-shifted (also spatially unresolved) clump close to the position of the S protostar. 
This picture is confirmed by the  HDCO(4$_{1,4}$–3$_{1,3}$) channel map high-velocity emission shown in Fig. \ref{fig:hdco38-channel}.  
The HDCO and p-H$_{2}$CO red-shifted emission are brighter than the blue-shifted one. This behavior is well in agreement with what found by 
\citet{Bianchi2020} using CH$_3$OH lines (as well as methyl formate, HCOOCH$_3$, and ethanol, CH$_3$CH$_2$OH) as extracted from the FAUST dataset \citep[see also][]{Kang2026}. The authors found the same velocity gradient moving from North (red) to South (blue), and interpreted this pattern as a rotating (North-red/South-blue) bright hot-corino (with excitation temperatures up to $\sim$ 300 K) associated with N, suggesting at the same time the occurrence of a second, fainter, hot-corino (with excitation temperatures up to $\sim$ 200 K) rotating around the S object (see their Fig. 1).

These findings have been very recently confirmed and discussed using further ALMA observations of a large number of organic complex species obtained with a spatial resolution of $\sim$ 20 au, and reported by \citet[][see their Fig. 4]{Cruz2025}. 
Wrapping up, interpreting the velocity gradients along the north–south axis is particularly challenging, as both protostars exhibit a consistent rotational pattern with red-shifted emission to the north and blue-shifted emission to the south. While, the systemic velocity of the L1551 IRS5 N protostar is $\simeq$ +7.5 km s$^{-1}$ \citep{Bianchi2020,Cruz2025}, that of the S protostar has been estimated as +6.2 km s$^{-1}$ by \citet{Bianchi2020}, and +5.2 km s$^{-1}$ by \citet{Cruz2025}. Therefore, the northern emission at velocities above +7.5 km s$^{-1}$ and the southern emission below +6.2 km s$^{-1}$ can be distinctly attributed to protostars L1551 IRS5 N and S, respectively. In contrast, the velocity range between +6.2 km s$^{-1}$ and +7.5 km s$^{-1}$, within the area between the two protostars, likely reflects a superposition of multiple velocity components.

\begin{figure*}
\begin{center}
\includegraphics[angle=0,scale=0.3]{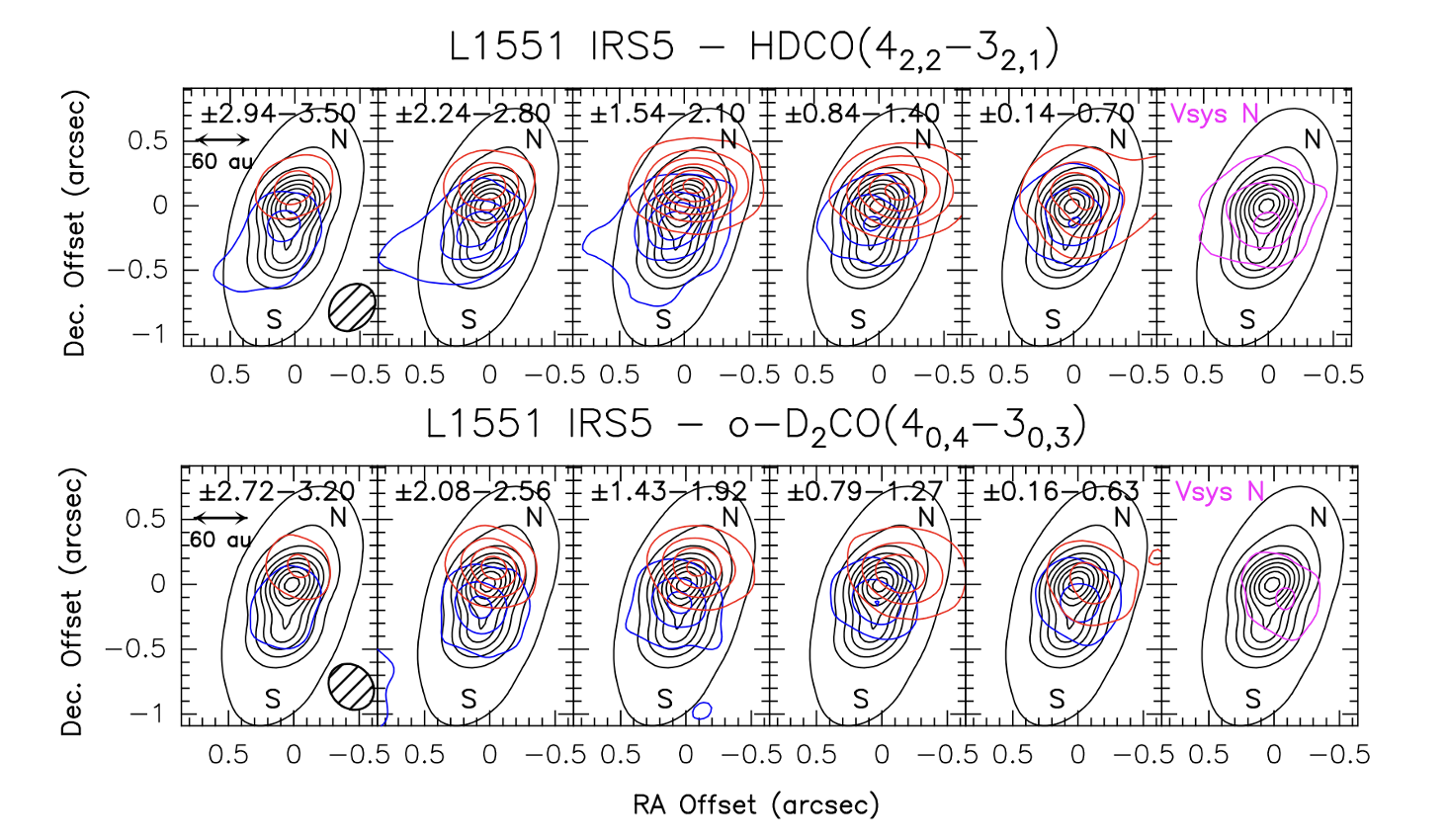}
\caption{Kinematics of the inner region
of the L1551 IRS5 N+S binary system as imaged by the HDCO(4$_{2,2}$ -- 3$_{2,1}$) emission ($E_{\rm up}$ = 63 K, Upper panel), and o-D$_2$CO emission using the 4$_{0,4}$ -- 3$_{0,3}$ ($E_{\rm up}$ = 28 K, Lower panel) line.
The red- and blue-shifted HDCO emissions shown in the velocity channel maps are overlaid on the continuum emission (black contours, see Fig. \ref{fig:mom0}). First contours and steps correspond to 3$\sigma$, and 5$\sigma$, respectively. Angular offsets refer to the coordinates of the continuum peak associated with the IRS5-N protostar: $\alpha_{\rm J2000}$ = 04$^{\rm h}$\,31$^{\rm m}$\,34$\fs$16, $\delta_{\rm J2000}$ = +18$\degr$\,08$\arcmin$\,04$\farcs$62. 
The synthesised beam (drawn in the Left panels) is 0$\farcs$40 $\times$ 0$\farcs$32 (PA = --58$\degr$), for the HDO image, and 0$\farcs$38 $\times$ 0$\farcs$33 (PA = 40$\degr$), for the o-D$_2$CO image.
For sake of clarity, we averaged the original HDO datacube with a velocity resolution of 0.14 km s$^{-1}$ producing with channels 0.70 km s$^{-1}$ wide. The blue- and red-shifted emission integrated over velocity intervals switched by the value reported in each panel with respect to the systemic velocity of the N protostar \citep[+7.5 km s$^{-1}$,][]{Bianchi2020}, see the magenta contours. The 3$\sigma$ value for the HDO channels is 15 mJy km s$^{-1}$ beam$^{-1}$ (for velocities shifted by less than
0.70 km s$^{-1}$), and 11 km s$^{-1}$ beam$^{-1}$ for larger velocities. The original o-D$_2$CO(4$_{0,4}$ -- 3$_{0,3}$) datacube has been averaged producing channels 0.63 km s$^{-1}$ wide. The 3$\sigma$ value of the o-D$_2$CO map is 12 mJy km s$^{-1}$ beam$^{-1}$ (for velocities shifted by less than 0.63 km s$^{-1}$), and 6 km s$^{-1}$ beam$^{-1}$ for larger velocities.}
\label{fig:2panels}
\end{center}
\end{figure*}

Figure \ref{fig:2panels} shows the channel maps 
of the HDCO(4$_{2,2}$ -- 3$_{2,1}$), and o-D$_{2}$CO(4$_{0,4}$--3$_{0,3}$) emissions, respectively. Also in this case, the systemic
velocity of the L1551 IRS5 N protostar, +7.5 km s$^{-1}$, is adopted as the reference. The 
HDCO(4$_{2,2}$ -- 3$_{2,1}$), and o-D$_{2}$CO(4$_{0,4}$--3$_{0,3}$) kinematics resemble what was found using the HDCO(4$_{1,4}$–3$_{1,3}$) line: two compact northern (red-shifted), and southern (blue-shifted), spatially unresolved clump. 

The present findings show that in the inner 100 au
of the L1551 IRS5 protostellar region, deuterated formaldehyde is expected to be associated with the hot gas (up to 200--300 K) rotating around the two
protostars. Thus, the presence of deuterated formaldehyde is correlated with the two hot-corinos. The analysis of the deuteration will be done using two representative positions, marked
by magenta crosses in Fig. \ref{fig:hdco38-channel}, and having spatial offsets of (+0$\farcs$12, --0$\farcs$44), and (+0$\farcs$01, +0$\farcs$15) with respect to the position of the N protostar.

\subsection{L1551 IRS5: Deuteration in the SE accreting streamer}
\label{sec:deuteration}

To measure the formaldehyde deuteration, we derived the column densities of HDCO, and D$_2$CO towards the three representative positions
(marked in Figs. \ref{fig:hdco38-channel} and \ref{fig:streamer}) of the hot-corinos, and of the SE streamer. Figure \ref{fig:spectra} shows
spectra in brightness temperature ($T_{\rm B}$ scale) of p-H$_{2}$CO(3$_{0,3}$--2$_{0,2}$), HDCO(4$_{1,4}$--3$_{1,3}$),
HDCO(4$_{2,2}$--3$_{2,1}$),
o-D$_{2}$CO(4$_{0,4}$--3$_{0,3}$),
and o-D$_{2}$CO(4$_{2,3}$--3$_{2,2}$).
Table \ref{tab:spectralfit} reports,
for each of the three positions, the intensity
of each line integrated over the velocity ranges
selected in light of the analysis of the channel maps\footnote{Using the datacubes at their native spectral resolution} (Sect. \ref{sec:large}, and \ref{sec:small}):
+2.0,+4.5 km s$^{-1}$ (Blue emission around the protostars), +10.0,+12.5 km s$^{-1}$ (Red emission around the protostar), and +3.5,+5.8 km s$^{-1}$ (SE blue-shifted streamer). Note that the high-excitation o-D$_{2}$CO(4$_{2,3}$--3$_{2,2}$) emission is not detected in the SE streamer, while its emission 
in the protostellar hot-corinos is severely blended with other lines due to CH$_3$OCHO, and CH$_3$CH$_2$CN (see Fig. \ref{fig:spectra}, Fig. \ref{fig:d2co63-channel}, and Sect. \ref{sec:d2co-50K}). Consequently, the o-D$_{2}$CO(4$_{2,3}$--3$_{2,2}$) line was not taken into account for determining the level of deuteration.

The column densities have been derived assuming LTE (Local Thermodynamic Equilibrium) conditions\footnote{Possible effects due to non-LTE conditions are discussed in Sect. \ref{sec:sect53}}, optically thin emission, and an ortho/para ratio equal to 3 (for H$_2$CO), and 2 (D$_2$CO), see e.g. \citet{Roberts2007}. Under these assumptions, a first-order estimate of the excitation temperature ($T_{\rm ex}$) can be derived using the two HDCO lines at different upper level excitation:

\begin{equation} \label{eq:equationrad}
    T_{\rm ex} = (Eup_2-E_{\rm up1}\left[ln\left(\frac{\int_1 \rm T_b\:dv \times \nu_2 \times S_2}{\int_2 \rm T_b\:dv \times \nu_1 \times S_1}\right)\right]^{-1},
\end{equation}

where the labels 1 and 2 are for the HDCO lines at $E_{\rm up}$ = 38 K and 63 K, respectively (see Tab. \ref{tab:lines}), $\int T_b\:dv$ is the line emission in K km s$^{-1}$
(brightness temperature scale), and $S$ is the line strength ($S_{\rm 1}$ $\simeq$ 3.9, $S_{\rm 2}$ $\simeq$ 2.7), derived from the CDMS database \citep{Muller2005,Endres2016}.
This relies on the assumption that the three species trace the same component, a hypothesis further supported by the similarity of the spatial distributions as well as of extracted line profiles at each location. 
To verify this assumption, all lines extracted from the SE streamer were smoothed to a common spectral resolution of 1.19 km s$^{-1}$, matching that of the HDCO(4$_{1,4}$--3$_{1,3}$) transition, the lowest resolution in the current dataset. The resulting profiles, shown in Fig. \ref{fig:spectra}, confirm a consistent spectral pattern.

The excitation temperature derived from the two HDCO lines are (see Tab. \ref{tab:spectralfit}): 144$\pm$44 K (Blue emission around the protostars), 205$\pm$97 K (Red emission around the protostars), and 57$\pm$24 K (SE streamer).
Consequently, the HDCO total column densities are
$N_{\rm HDCO}$ = 2.5$\pm$0.2 $\times$ 10$^{14}$ cm$^{-2}$ (Blue), 5.5$\pm$0.7 $\times$ 10$^{14}$
cm$^{-2}$ (Red), and 2.4$\pm$0.9 $\times$ 10$^{13}$
cm$^{-2}$ (SE streamer). On the other hand, the D$_2$CO total column densities are
$N_{\rm D_2CO}$ = 1.1$\pm$0.7 $\times$ 10$^{14}$ cm$^{-2}$ (Blue), 2.6$\pm$1.5 $\times$ 10$^{14}$
cm$^{-2}$, and 1.4$\pm$0.3 $\times$ 10$^{13}$
cm$^{-2}$ (SE streamer). Finally, Tab. \ref{tab:spectralfit} reports also the column densities derived, using the same approach described above, for the (non-deuterated) main isotoplogue of formaldehyde.

From the obtained column densities towards the selected positions, we estimate the abundance ratios [HDCO]/[H$_2$CO] = $N_{\rm HDCO}/N_{\rm H_2CO}$, [D$_2$CO]/[H$_2$CO] = $N_{\rm D_2CO}/N_{\rm H_2CO}$, and [D$_2$CO]/[HDCO] = $N_{\rm D_2CO}/N_{\rm HDCO}$.
Taking into account the uncertainty on the temperature estimates, the deuteration of formaldehyde in the hot-corino shows [HDCO]/[H$_2$CO] ratio ranging from approximately 0.18 to 0.96, while  [D$_2$CO]/[H$_2$CO] $=0.08-0.22$. In the SE streamer we found [HDCO]/[H$_2$CO] $\simeq0.22-0.30$, and [D$_2$CO]/[H$_2$CO] $= 0.11-0.22$.
In Sect. \ref{sec:discussion}, the present measurements will be compared
with previous estimates of formaldehyde deuteration obtained for Class 0 hot-corinos and outflow cavities and a Class I
protoplanetary disk.

\begin{table*}
\caption{Formaldehyde deuteration in the L1551 protostellar system.} 
\small
\begin{centering}
     \begin{tabular}{lcccccccc}
     \hline
Species-$E_u$ & Velocity range & Intensity & $T_{\rm ex}$ & $N$ &[X]/[H$_{2}$CO] &  [D]/[H]$^a$ & [D$_{2}$CO]/[HDCO] & [D]/[H]$^a$  \\
 & (km s$^{-1}$)  & (K km s$^{-1}$) & (K)  & (cm$^{-2}$) & ($\%$) & ($\%$) & ($\%$)  & ($\%$) \\
\hline
\multicolumn{9}{c}{High Velocity Blue Inner (+0$\farcs$12, --0$\farcs$44)$^b$}\\
\hline 
H$_2$CO-21 K &  +2.0 -- +4.5 & 21.7(0.2) & 144$^c$ &  $1.1(0.4) \times 10^{15}$ & -- & -- & -- & -- \\
HDCO-38 K & +2.0 -- +4.5 & 8.8(0.2) &  144(44)  & $2.5(0.2) \times 10^{14}$   & 18--33 & 9--16 & -- & -- \\
HDCO-63 K   & +2.0 -- +4.5 &  6.2(0.3) &  &  &  &  & & \\
D$_2$CO-28 K &  +2.0 -- +4.5 &  2.8(0.3) & 144$^c$ & $1.1(0.7) \times 10^{14}$ & 8--15 & 28--39 & 17--67 & 34--134 \\
D$_2$CO-50 K  & +2.0 -- +4.5 & $<$ 5.3$^d$ &  & &  &  & & \\
\hline
\multicolumn{9}{c}{High Velocity Red Inner (+0$\farcs$01, +0$\farcs$15)$^b$}\\
\hline 
H$_2$CO-21 K &  +10.0 -- +12.5 & 14.1(0.3)  & 205$^c$ & $1.2(0.7) \times 10^{15}$ & -- & -- & -- & -- \\
HDCO-38 K  &  +10.0 -- +12.5 & 12.4(0.6)  & 205(97) & $5.5(0.7) \times 10^{14}$ & 33--96 & 16--48 & -- & -- \\
HDCO-63 K  &  +10.0 -- +12.5& 9.2(0.3)  &  & &  & & & \\
D$_2$CO-28 K &  +10.0 -- +12.5  &  6.2(0.4)  & 205$^c$ & $2.6(1.5) \times 10^{14}$  & 21--22 & 46--47 & 23--66 & 46--132 \\
D$_2$CO-50 K  &  +10.0 -- +12.5 & $<$ 19.8$^d$ &  & &  & & & \\
\hline
\multicolumn{9}{c}{SE Streamer (+2$\farcs$65, --1$\farcs$86)$^b$}\\
\hline 
H$_2$CO-21 K &  +3.5 -- +5.8  & 6.4(0.2) & 57$^c$ & $1.0(0.5) \times 10^{14}$ & -- & -- & -- & -- \\
HDCO-38 K  &  +3.5 -- +5.8   &  2.4(0.2) &  57(24) & $2.4(0.9) \times 10^{13}$ & 22--30 & 11--15 & -- & -- \\
HDCO-63 K  &    +3.5 -- +5.8  & 1.3(0.3) &  & &  & & & \\
D$_2$CO-28 K &   +3.5 -- +5.8   & 1.6(0.2) & 57$^c$ & $1.4(0.3) \times 10^{13}$ & 11--22 & 33--47 & 52--73 & 104--146 \\
D$_2$CO-50 K &   +3.5 -- +5.8   & $\leq$ 0.9$^e$ &  &  & & & & \\
\hline
     \end{tabular}
\end{centering}

 Notes: Velocity ranges used for line integration (see Fig. \ref{fig:spectra}), integrated line intensities, excitation temperature ($T_{\rm ex}$), molecular column densities ($N$), abundance ratios, and D/H ratios towards the inner rotating region associated with the L1551 IRS5 binary system, and the SE streamer. 
Angular offsets refer to the coordinates of the continuum peak associated with the IRS5-N protostar: $\alpha_{\rm J2000}$ = 04$^{\rm h}$\,31$^{\rm m}$\,34$\fs$16, $\delta_{\rm J2000}$ = +18$\degr$\,08$\arcmin$\,04$\farcs$62. For HDCO we report the intensity of both lines, indicating their $E_{\rm up}$ (38 K, and 63 K) in parenthesis next to the intensity. The excitation temperature is derived from the ratio of the HDCO lines. For H$_2$CO and D$_2$CO, $T_{\rm ex}$ is assumed to be equal to that derived from HDCO. $^a$ Depending on the isotopologues considered, the [D]/[H] ratio can be derived as (i) 0.5 $\times$ [HDCO]/[H$_{2}$CO], (ii) $\sqrt{\rm [D_2CO]/[H_2CO]}$, (iii) 2 $\times$ [D$_{2}$CO]/[HDCO]. These expression are valid only if the H and D addition and abstraction reactions to and from frozen CO on the grain-surfaces are neglected \citep{Persson2018}.
 $^b$ Angular offsets refer to the coordinates of the continuum peak associated with the IRS5-N protostar: $\alpha_{\rm J2000}$ = 04$^{\rm h}$\,31$^{\rm m}$\,34$\fs$16, $\delta_{\rm J2000}$ = +18$\degr$\,08$\arcmin$\,04$\farcs$62. 
 $^c$ $T_{\rm ex}$ (and the corresponding uncertainty) assumed from $T_{\rm ex}$ estimated from the HDCO emission lines.
 $^d$ The o-D$_{2}$CO(4$_{2,3}$ -- 3$_{2,2}$) emission from the HV Red and Blue Inner regions
 \citep[associated with hot-corino chemistry][]{Bianchi2020} are plausibly contaminated by CH$_3$OCHO, and CH$_3$CH$_2$CN emission (see text, and Fig. \ref{fig:spectra}). Namely: CH$_3$OCHO(19$_{12,7}$ -- 18$_{12,6}$) A (233655.342 MHz), and E (233649.88 MHz) E. The upper
 level excitation is E$_{\rm u}$ = 208 K, and the Einstein coefficient log(A$_{\rm ij}$) = --3.9, as reported in the Jet Propulsion Laboratory molecular database\footnote{\url{https://spec.jpl.nasa.gov/}} \citep{Pickett1998};
CH$_3$CH$_2$CN(26$_{4,23}$ -- 25$_{4,22}$), at
233654.02 MHz, with E$_{\rm u}$ = 169 K, and
log(A$_{\rm ij}$) = --3.0 \citep[from the CDMS catalogue][]{Muller2005,Endres2016}.
$^e$ Upper limit corresponding to the 3$\sigma$ noise value. Using this upper limit, and adopting LTE conditions, the o-D$_2$CO line ratios indicates kinetic temperatures less than 60 K.
\\   
\label{tab:spectralfit}
\end{table*}

\section{Discussion} \label{sec:discussion}

\subsection{Comparison with previous measurements of H$_2$CO deuteration in protostellar regions}

The measurements of formaldehyde deuteration in L1551 are here compared with previous etimates obtained in other low-mass protostars. More specifically, we have chosen prior studies conducted with interferometers to help distinguish the emission originating from the various physical components within a protostellar system.
Unresolved emitting components within the beam could alter the column densities by a factor ranging from two to several as already suggested by e.g. \citet{Parise2006}, and \citet{Persson2018}.

Figure \ref{fig:deuteration} shows the
abundance ratios [HDCO]/[H$_2$CO] (Upper panel), and [D$_2$CO]/[HDCO] (Lower panel) 
estimated using data with a spatial resolutions $\simeq$ 50--60 au. The estimates obtained for the L1551 hot corino and the L1551 SE accretion streamers are compared with those derived towards Class 0 protostars \citep{Persson2018,Manigand2020,Evans2023,Mercimek2025}, outflow molecular cavities \citep{Chahine2024,Mercimek2025}, and the IRS63 protoplanetary disk \citep{Podio2024}. 

The [HDCO]/[H$_2$CO] ratios observed in the L1551 hot-corinos (0.18--0.96, see Table \ref{tab:spectralfit}), lies near the upper limit of the range estimated for protostellar hot corinos at temperature of approximately 100 K (blue points), such as that found in VLA1623-2417 A \citep[125$\pm$60 K,][]{Mercimek2025}, IRAS16294-2224 A \citep[155$\pm$31 K,][]{Manigand2020} and B \citep[106$\pm$13 K,][]{Persson2018}, and [BHB2007] 11 \citep[93--98 K,][]{Evans2023}.
Interestingly, also the [HDCO]/[H$_2$CO] value
derived in the inner 50 au of the IRS63 disk
\citep[39--49 K,][]{Podio2024} is in a reasonable agreement with what measured in hot-corinos, suggesting that 
there is no evolution of deuteration from the inner protostellar regions to protoplanetary disk.

In addition, the data indicate that:
[D$_2$CO]/[HDCO] ratio in the L1551 hot-corinos is similar to the [HDCO]/[H$_2$CO] ratio, and therefore [D$_2$CO]/[HDCO] over [HDCO]/[H$_2$CO] is far exceeding the 1/4 value predicted by statistical considerations, once adopting a grain surface formation route \citep{Turner1990,Charnley1997}. 
As a matter of fact, the 1/4 value is based on the assumption that the CO+H and CO+D reaction pathways have identical transmission probabilities. If so,
the deuterium fractionation ratio, [D]/[H], could be derived from the abundance ratio between a deuterated isotopologue and its main conformer, accounting for the statistical distribution of deuterium atom placements \citep[e.g.,][]{Persson2018,Manigand2019}. Specifically: [D]/[H] = 0.5 × [HDCO]/[H$_2$CO], [D]/[H] = $\sqrt{\rm [D_2CO]/[H_2CO]}$, and [D]/[H] = 2 × [D$_2$CO]/[HDCO]. 
Table \ref{tab:spectralfit} reports for completeness the [D]/[H] values as derived in this way from [HDCO]/[H$_2$CO] (9\%--48\%), and [D$_2$CO]/[HDCO] (34\%--146\%).
However, note that these relationships, and the consequent derived [D]/[H] values, cannot explain the observed ratios of singly and doubly deuterated formaldehyde, including those presented here.
This has indeed been noted in previous works on formaldehyde deuteration \citep[e.g.][]{Persson2018}, and confirmed by the measurements plot in Fig. \ref{fig:deuteration}, with the exception of VLA1623-A, which is consistent with the statistical ratio of 1/4. The commonly accepted explanation is that the H and D addition and abstraction reactions to and
from frozen CO on the grain-surfaces have to be taken into account. 
\citet{Chahine2024}, and \citet{Podio2024} in their Figures 3, and 4, respectively, well illustrate the expected chemical network for formaldehyde deuteration, as e.g. reviewed by \citet{Ceccarelli2014}, and \citet{Tsuge2023}.
Conversely, in the gas phase
\citep[see e.g.][]{Roberts2007}, the formation of deuterated formaldehyde primarily occurs through a sequence of reactions initiated by CH$_3^+$ ions. These ions react with HD to produce CH$_2$D$^+$, which subsequently leads to the generation of HDCO. In this case [HDCO]/[H$_2$CO] values of 0.2 can be reached. Nevertheless, even under gas-phase conditions, the observed high [D$_2$CO]/[HDCO] ratio cannot be reproduced. 
Finally, a word of caution is warranted, as the optically thin assumption may not be valid for H$_2$CO emission toward protostellar hot corinos. This would imply an overestimation of the [HDCO]/[H$_2$CO] abundance ratio in these regions. Consequently, it is essential to focus on the [D$_2$CO]/[HDCO] ratio, which minimises optical depth effects.

Wrapping-up, the most plausible explanation for the observed high abundance of D$_2$CO is its release into the gas phase from grain mantles, where it was originally synthesised during the prestellar stage.
Cold and dense prestellar cores undergoing complete freeze-out, a buildup of dust coated with thick icy mantles is present in the central regions. This environment promotes the  addition and abstraction reactions (see above) of H and D to/from frozen CO \citep[e.g.][]{Taquet2012b, Podio2024},
as evidenced by the elevated [HDCO]/[H$_2$CO] and [D$_2$CO]/[H$_2$CO] ratios observed in these regions \citep{Ceccarelli2014,Caselli2022}.
More precisely, the [D$_2$CO]/[H$_2$CO] ratio measured with the IRAM 30-m telescope in the prototypical prestellar core L1544 is in the $\simeq$ 1\%-10\% range \citep{Bacmann2003, Chacon2019}.

In the following section, the deuteration of the SE L1551 streamer will be discussed in light of recent [D]/[H] measurements in outflow cavities.

\subsection{H$_2$CO deuteration in accreting streamers and outflow cavities}

The [HDCO]/[H$_2$CO] ratio estimated in the SE L1551 streamer is in agreement with the values measured in the inner 50 au of protostellar sources, both Class 0 and I hot-corinos and protoplanetary disks. Moreover, the deuteration in the SE L1551 streamer aligns, within a factor of two, with the measurement obtained in the outflow cavity of VLA1623 A by \citet{Mercimek2025}. This suggests that the material in these extended components (streamers and outflows) has the same origin of that observed in the inner 50-60 au, pointing towards an inheritance from the prestellar stage.

The [D$_2$CO]/[HDCO] ratio provides critical insight into the underlying chemical processes. Recently, \citet{Chahine2024},
in the context of the ALMA FAUST project, imaged the system NGC1333 IRAS4A, including the extended outflow cavities
(at a temperature of about 25 K).
The authors reveal a consistent decrease in the deuteration ratio with increasing (projected) distance from the protostar. 
More specifically, on average the [D$_2$CO]/[HDCO] ratio decreases from 0.24--0.53 at distances from the protostars of about 2000 au to $\sim$ 0.10 at $\simeq$ 3800 au.
These findings have been interpreted as indicative of the volume density distribution within the prestellar core surrounding NGC1333 IRAS4A, which diminishes outward from the center where protostars are expected to emerge. 

We note that neither HDCO nor D$_2$CO emission is clearly detected within the southern outflow cavity of L1551
(see Fig- \ref{fig:mom0}). 
In order to estimate the 
formaldehyde deuteration in the L1551 outflow cavity, we used the p-H$_2$CO detection
and the HDCO(4$_{1,4}$--3$_{1,3}$) 3$\sigma$ upper limit at (+0$\farcs$8,--3$\farcs$5) relative to protostar N, assumed LTE emission, and a temperature range of 25--50 K \citep{Sabatini2025}.
We derive an upper limit on the [HDCO]/[H$_2$CO] ratio of 0.1 (at 25 K) or 0.3 (at 50 K).

\subsection{On the origin of H$_2$CO deuteration in accreting streamers}
\label{sec:sect53}

In a protostellar environment, species frozen in dust mantles can be injected into the gas phase mainly through (i) thermal desorption, either due to protostellar heating or local shock-induced heating, and (ii) sputtering due to shocks.
The two HDCO lines observed in the SE L1551 streamer
allow us to measure an estimate of the excitation temperature ($T_{\rm ex}$).
In the case of the blue- and red-shifted positions associated with the hot-corino(s), see Tab. \ref{tab:spectralfit}, 
$T_{\rm ex}$ is, taking into account the uncertainties, $\simeq$ 100-300 K, clearly indicating thermal desorption. 
On the other hand, the excitation temperature in the SE L1551 streamer is 57$\pm24$ K. 
The dust temperature at the distance of 300 au from the protostars, where the measure of the H$_2$CO deuteration in the streamer has been derived, can be estimated using the standard equation reported by \citet{Ceccarelli2000}:
T$_{\rm dust}$ = 75 $\times$ (L$_{\rm star}$/27 L$_{\rm \odot}$)$^{\rm 1/4}$ $\times$ ($d$/150 au)$^{\rm -1/2}$ K,
where $d$ is the distance from the heating system.
The most recent measure of the total luminosity of the L1551 IRS5 binary is L$_{\rm bol}$ $\simeq$ 29 L$_{\rm \odot}$ \citep{Green2013,Galli2019}. As a consequence, assuming LTE conditions, and that the thermal emission is not partially absorbed by the
protostellar disks and/or by the circumbinary disk, the expected temperature at 300 au is 54 K. This value is in agreement with the $T_{\rm ex}$ derived from HDCO, and, thus, 
a thermal desorption of deuterated species in the SE L1551 streamer cannot be excluded. 

An alternative scenario is that a temperature around 57 K
is the consequence of an occurrence of a shock.
The linewidth of the HDCO, and D$_2$CO profile in the streamer is quite small, $\sim$ 1--2 km s$^{-1}$. This rules out the presence of strong shocks, typically seen along protostellar jets, that are characterised by shock velocities of no less than 10 km s$^{-1}$ \citep[e.g.][]{Podio2021}. However, one possible explanation for the relatively high temperature in the streamer is the occurrence of mild shocks with velocities around 1 km s$^{-1}$. These shocks may be triggered by gas accretion through the streamer, leading either to sputtering of dust mantles or to a modest increase in the gas and dust temperatures, which may promote thermal desorption of mantle species into the gas phase. Interestingly, this possibility has been invoked by
\citet{Codella2024} to explain a temperature of 33 K derived
using two SO lines observed in the very long streamer 
at $\sim$ 390 au from the VLA1623 A+B system, associated with a bolometric luminosty of $\sim$ 1 L$_{\rm \odot}$, lower than that
of the L1551 IRS5 system. In the VLA1623 A+B case, the occurrence of a shock is needed to explain the increase of SO abundance in that position of the infalling streamer. In the L1551 IRS5 case, both the release of HDCO and D2CO from dust into the gas in the streamer can be explained by thermal desorption, either due to protostellar heating or shock-induced heating, as well as by dust sputtering. 

\begin{figure*}
\begin{center}
\includegraphics[angle=0,scale=0.65]{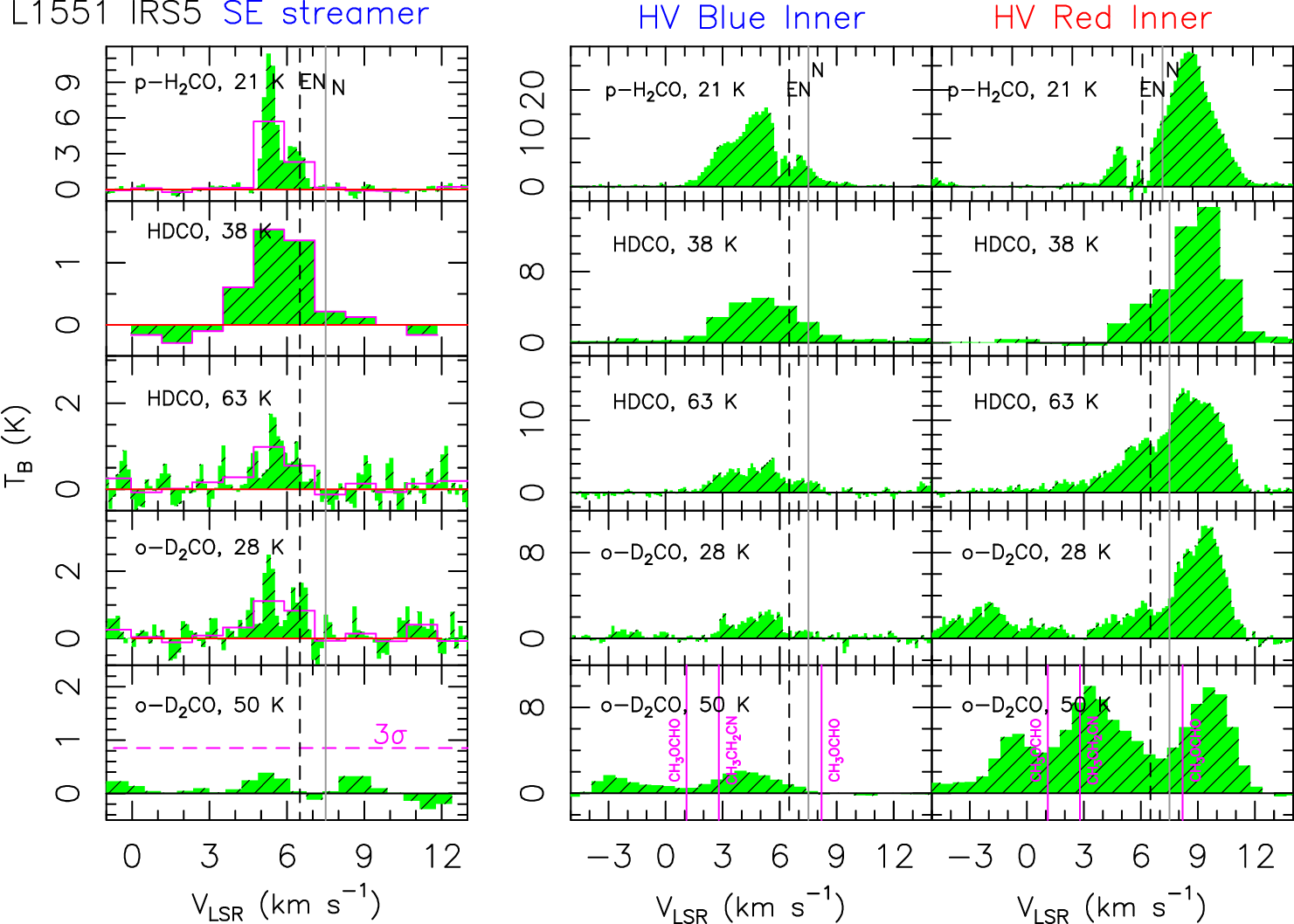}
\caption{{\it From left to right:} Spectra in brightness temperature ($T_{\rm B}$ scale) of 
p-H$_{2}$CO(3$_{0,3}$--2$_{0,2}$) (Upper-Middle), HDCO(4$_{1,4}$--3$_{1,3}$),
HDCO(4$_{2,2}$--3$_{2,1}$),
o-D$_{2}$CO(4$_{0,4}$--3$_{0,3}$),
and o-D$_{2}$CO(4$_{2,3}$--3$_{2,2}$)
extracted at the positions in the SE blue-shifted streamer and at the  
high-velocity blue- and red-shifted 
peaks associated with the L1551 IRS5 binary system (see text). The three positions (listed in Tab. 2) are identified with magenta crosses in Figs. \ref{fig:hdco38-channel} and \ref{fig:streamer}.
Note that for the streamer position we report (in magenta) also the profile resampled to the spectral resolution of the HDCO(4$_{1,4}$--3$_{1,3}$) line (1.19 km s$^{-1}$, see Table \ref{tab:lines}).
The grey vertical lines at $+7.5$ km s$^{-1}$ indicate the systemic velocity of the IRS5-N protostar \citep{Bianchi2020}, while the 
black vertical dashed lines at $+6.5$ km s$^{-1}$ point to the 
systemic velocity of the L1551 IRS5 molecular envelope \citep{Duran2025}.}
 \label{fig:spectra}
\end{center}
\end{figure*}

\begin{figure*}
\sidecaption
\includegraphics[angle=0,scale=0.5]{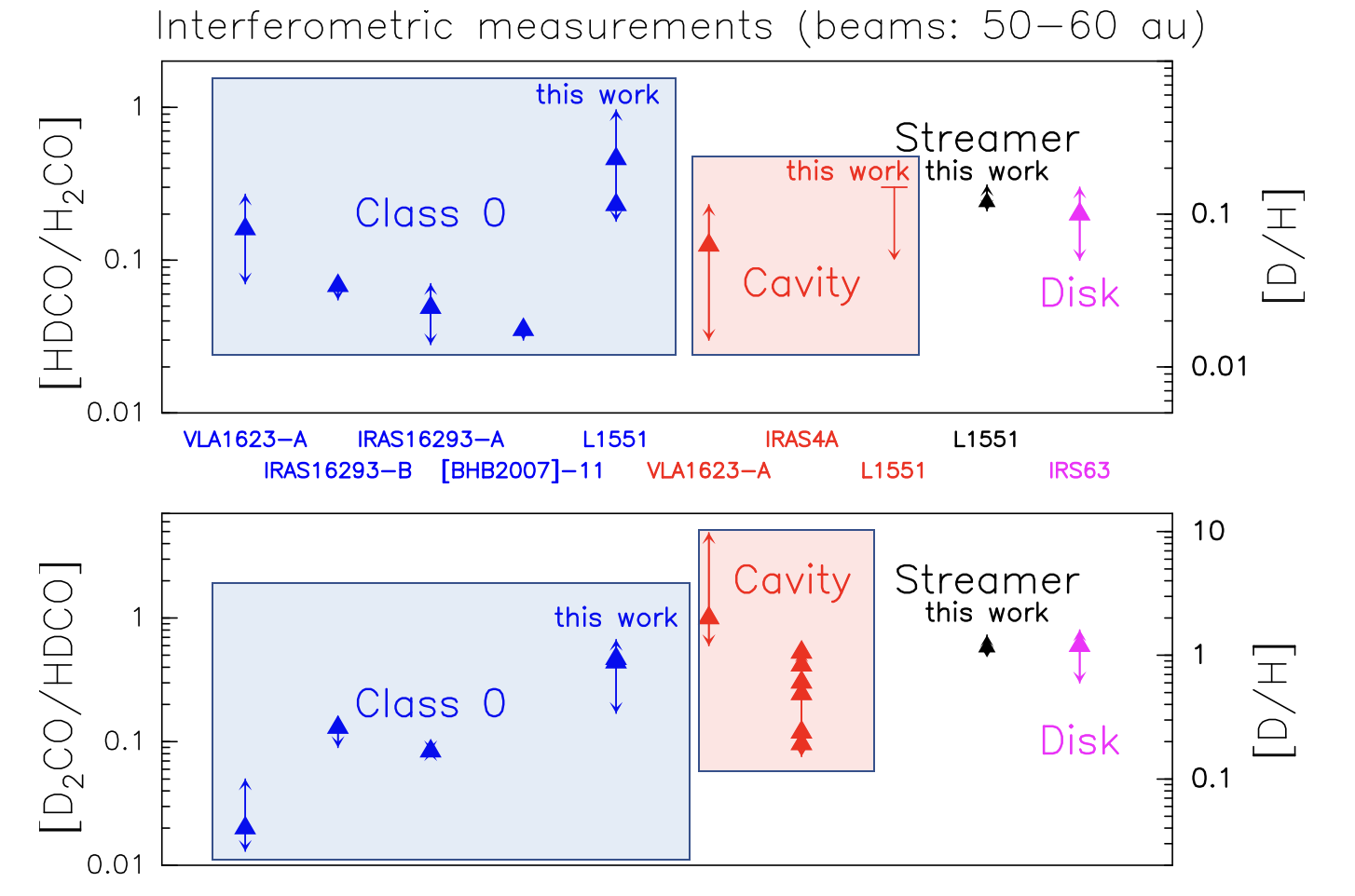}
\caption{Abundance ratios [HDCO]/[H$_2$CO] (Upper panel), and [D$_2$CO]/[HDCO] (Lower panel) 
estimated using interferometric images. The spatial resolutions are $\simeq$ 50--60 au. The present data on L1551 (hot-corinos, SE streamer, and the [HDCO]/[H$_2$CO] upper limit for the outflow cavities) are compared with 
those previously derived towards Class 0 protostars \citep[blue points,][]{Persson2018,Manigand2020,Evans2023,Mercimek2025}, outflow cavities \citep[red points,][]{Chahine2024,Mercimek2025}, and disks
\citep[magenta points,][]{Podio2024}. The blue and red insets indicate the deuteration range derived from the measurements toward hot corinos, and outflow cavities, respectively.  The source names are below the top panel.
}
 \label{fig:deuteration}
\end{figure*}

To assess the possible impact of non-LTE excitation in the lower-density environment of the SE streamer, we performed exploratory RADEX\footnote{https://home.strw.leidenuniv.nl/~moldata/radex.html} calculations \citep{vandertak2007} using newly calculated state-to-state collisional rate coefficients for the HDCO-H$_2$ and D$_2$CO-H$_2$ systems \citep{Jankowiak2026}.
We focused this analysis on the SE streamer rather than on the denser hot-corino regions, where LTE conditions are likely a better approximation. The gas density was assumed to be varied over $n_{\rm H_2}=1\times10^5$--$3\times10^6~{\rm cm^{-3}}$, adopting $T_{\rm kin} = 30$--60 K. For $T_{\rm kin} = 60$~K, the inferred column densities are $N({\rm HDCO})=(1.3$--$2.8)\times10^{13}~{\rm cm^{-2}}$ and $N({\rm D_2CO})=(0.4$--$1.4)\times10^{13}~{\rm cm^{-2}}$, while for $T_{\rm kin} = 30$~K they are $N({\rm HDCO})=(1.4$--$2.8)\times10^{13} {\rm cm^{-2}}$ and $N({\rm D_2CO})=(0.4$--$1.2)\times10^{13}~{\rm cm^{-2}}$.  
These values are broadly consistent with the LTE-derived [D$_2$CO]/[HDCO] ratio of 0.52-0.73. Thus, the derived high D$_2$/D is not severely affected by non-LTE effects. We also note that the temperature for non-LTE estimates is assumed. At temperatures lower than 30 K the low-excitation HDCO and D$_2$CO transitions may become optically thick. If this would the case, the actual temperature could be lower than the LTE-derived value of $\sim$60~K and the column densities could be close to, or above, the upper end of the above ranges. Such a situation would only strengthen the conclusion that the formaldehyde deuteration in the streamer is unusually high compared with simple statistical expectations.

\section{Summary and conclusions} \label{sec:conclusions}

As part of the FAUST ALMA Large Program, the L1551 IRS5 protostellar system was observed at 1.2–1.3 mm in the p-H$_2$CO(3$_{0,3}$--2$_{0,2}$), HDCO(4$_{1,4}$--3$_{1,3}$),
HDCO(4$_{2,2}$--3$_{2,1}$),
o-D$_{2}$CO(4$_{0,4}$--3$_{0,3}$),
and o-D$_{2}$CO(4$_{2,3}$--3$_{2,2}$) emission lines, achieving a spatial resolution of 50 au. 
The key findings are listed below:

\begin{itemize}

\item
The emission from both HDCO lines, together with the low-excitation (Eup = 28 K) o-D$_{2}$CO, closely follow the spatial distribution of
p-H$_{2}$CO, displaying a pronounced peak near the protostars. In addition, both HDCO, and o-D$_{2}$CO transitions reveal signatures of the surrounding molecular envelope and, most notably, exhibit distinct emission arising from the SE blue-shifted streamer, infalling towards the central binary system;

\item 
Focusing on the inner 100 au of the S+N protostellar system, both the deuterated species HDCO, and o-D$_{2}$CO exhibit velocity gradients along the north–south axis, consistent with previous findings from H$_2$CO and iCOMs. This behavior supports their association with the hot gas rotating around the two L1551 IRS5 protostars;

\item 
By comparing the two detected HDCO lines (assuming LTE, and optically thin emission) we
derived excitation temperatures of 144$\pm$44 K, and  205$\pm$97 K for the blue- and red-shifted  
emission around the protostars). For the SE accretion streamer the excitation temperature is lower, 57$\pm$24 K;

\item 
Assuming the excitation temperatures derived from HDCO (also for o-D$_{2}$CO, and p-H$_2$CO), the total column densities have been derived. For HDCO: $N_{\rm HDCO}$ $\simeq$ 3--6 $\times$ 10$^{14}$ cm$^{-2}$ (hot corinos), and 
$\simeq$ 2 $\times$ 10$^{13}$ cm$^{-2}$ (SE streamer).
For o-D$_{2}$CO: $\simeq$ 1-3 10$^{14}$ cm$^{-2}$,
and $\sim$ 10$^{13}$ cm$^{-2}$, for the hot corinos, and the SE streamer, respectively. Exploratory non-LTE calculations for the SE streamer give comparable column densities, although the lower-excitation HDCO and D$_2$CO lines may become moderately optically thick, particularly at lower temperatures;

\item 
Accounting for the associated uncertainties, the deuteration of H$_2$CO in the hot-corino gas exhibits a pronounced variation, with the [HDCO]/[H$_2$CO] ratio spanning $\simeq$ 18–96\%, and  [D$_2$CO]/[H$_2$CO] values between 8\% and 22\%. In the SE streamer, [HDCO]/[H$_2$CO]  is 22–30\%, while the [D$_2$CO]/[H$_2$CO] ratio lies in the range 11–22\%. The exploratory non-LTE calculations indicate that the corresponding [D$_2$CO]/[HDCO]
ratio remains high, supporting the conclusion that the D$_2$/D ratio in the streamer is enhanced;

\item The [HDCO]/[H$_2$CO] ratios detected in the L1551 hot corinos are consistent with those previously measured in other hot corinos using interferometric imaging at spatial resolutions of 50–60 au, as well as with values reported for the IRS63 protoplanetary disk. Interestingly, the [HDCO]/[H$_2$CO] ratio measured along the SE L1551 accretion streamer (at $\sim$300 au from the protostars) is consistent with that observed in the hot corinos, and both align with interferometric measurements obtained in the extended outflow cavity of VLA1623 A. This coherence indicates that the material in all these components shares a common origin with that found in the inner protostellar region, reinforcing the hypothesis of inheritance from the prestellar stage; 

\item 
The 
[D$_2$CO]/[HDCO] ratio in the L1551 hot-corinos and SE streamer are  quite similar to the [HDCO]/[H$_2$CO] one.
In turn all the L1551 [D$_2$CO]/[HDCO]  measurements are
in agreement with those measured in the IRS63 protoplanetary disk, and consistent with those measured in the VLA1623 A and IRS4A outflow cavities. Also these findings support the inheritance of formaldehyde deuteration from the protostellar environments to protoplanetary disks.
\end{itemize}

To conclude, the most likely explanation for the elevated abundance of D$_2$CO relative to HDCO observed in the L1551 system is its injection into the gas phase through desorption from grain mantles, where it was initially formed during the cold and dense prestellar stage.
The process responsible for releasing deuterated formaldehyde into hot corinos can be readily attributed to thermal desorption. In the case of the L1551 SE streamer, the release of both HDCO and D$_2$CO from dust can be attributed to thermal evaporation, driven by the high luminosity of the binary system, as well as to dust sputtering induced by mild shocks, triggered by gas accretion along the streamer. 
Following this first detection of deuterated formaldehyde in an accretion streamer, targeted observations of other streamers at varying distances from the central protostar(s) will be essential. Moreover, the inheritance scenario supported by the results reported in the present study can only be confirmed through rigorous statistical analyses utilizing multiple abundance ratios derived from interferometric observations.

\begin{acknowledgements}
We thank the anonymous referee for their instructive comments and suggestions. This project has received funding from the EC H2020 research and innovation
programme for: (i) the project "Astro-Chemical Origins” (ACO, No 811312), (ii) the European Research Council (ERC) project “The Dawn of Organic
Chemistry” (DOC, No 741002), and (iii) the European Research Council (ERC) project Stellar-MADE (No. 101042275, project Stellar-MADE).  CC, LP, and GS acknowledge 
the PRIN-MUR 2020  BEYOND-2p (Astrochemistry beyond the second period elements, Prot. 2020AFB3FX),
the PRIN MUR 2022 FOSSILS (Chemical origins: linking the fossil composition of the Solar System with the chemistry of protoplanetary disks, Prot. 2022JC2Y93), the project ASI-Astrobiologia 2023 MIGLIORA
(Modeling Chemical Complexity, F83C23000800005), and the INAF-GO 2023 fundings
PROTO-SKA (Exploiting ALMA data to study planet forming disks: preparing the advent of SKA, C13C23000770005). 
GS also acknowledges support from the INAF-Minigrant 2023 TRIESTE ("TRacing the chemIcal hEritage of our originS: from proTostars to planEts”).
This study is supported by a Grant-in-Aid from the Ministry of Education, Culture, Sports, Science, and Technology of Japan (JP20H05844, JP20H05845, and JP25H00676), Pioneering project in RIKEN (Evolution of Matter in the Universe), and JSPS Bilateral Program Number JPJSBP120243212 (SAKURA Program between JSPS and MEAE-MESR).
EB acknowledges contribution of the Next Generation EU funds within the National Recovery and Resilience Plan (PNRR), Mission 4 - Education and Research, Component 2 - From Research to Business (M4C2), Investment Line 3.1 - Strengthening and creation of Research Infrastructures, Project IR0000034 – “STILES - Strengthening the Italian Leadership in ELT and SKA”.
EB also acknowledges the Italian Ministry for Universities and Research under the Italian Science Fund (FIS 2 Call - Ministerial Decree No. 1236 of 1 August 2023) grant FIS-2023-00170.
This paper makes use of the following ALMA data: ADS/JAO.ALMA\#2018.1.01205.L. ALMA is a partnership of ESO (representing its member states), NSF (USA) and NINS (Japan), together with NRC (Canada), MOST and ASIAA (Taiwan), and KASI (Republic of Korea), in cooperation with the Republic of Chile. The Joint ALMA Observatory is operated by ESO, AUI/NRAO and NAOJ. The National Radio Astronomy Observatory is a facility of the National Science Foundation operated under cooperative agreement by Associated Universities, Inc. 
\end{acknowledgements}

\bibliographystyle{aa}
\bibliography{Mybib.bib} 

\begin{appendix} 

\begin{figure}[!ht]
\begin{center}
\includegraphics[angle=0,scale=0.7]{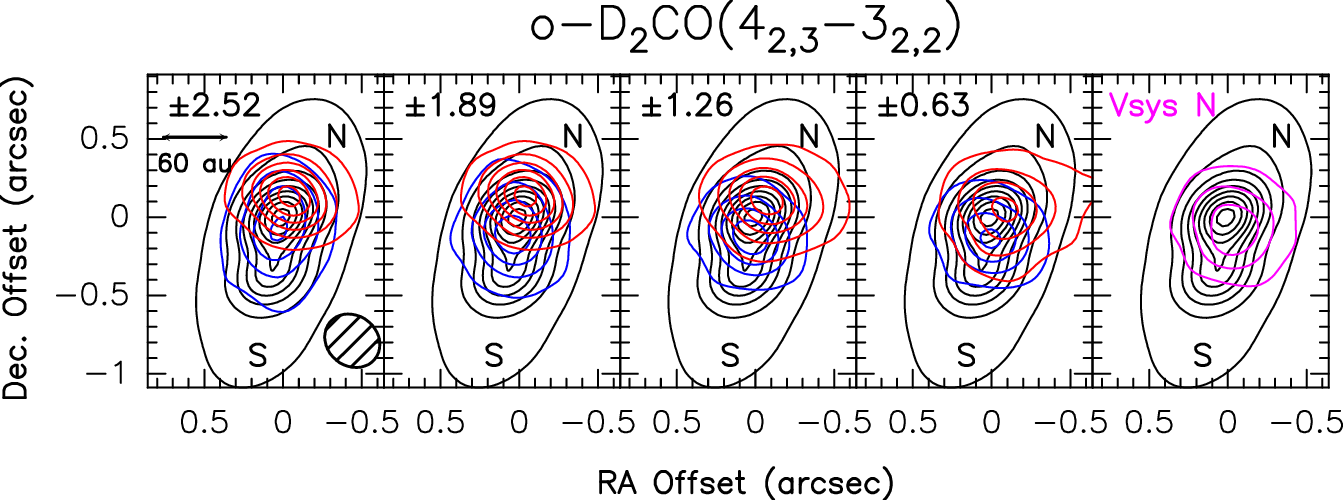} 
\caption{Kinematics of the inner region
of the L1551 IRS5 N+S binary system as imaged by 
o-D$_2$CO emission using the 4$_{2,3}$ -- 3$_{2,2}$ ($E_{\rm up}$ = 50 K) line. The red- and blue-shifted HDCO emissions shown in the velocity channel maps are overlaid on the continuum emission (black contours, see Fig. \ref{fig:mom0}). 
Note that the o-D$_{2}$CO(4$_{2,3}$ -- 3$_{2,2}$) emission from the HV Red and Blue Inner regions
 \citep[associated with hot-corino chemistry][]{Bianchi2020} are plausibly contaminated by: (i) CH$_3$OCHO(19$_{12,7}$ -- 18$_{12,6}$) A (233655.342 MHz, for a velocity shift with respect to o-D$_{2}$CO of $\Delta$v =  --6.4 km s$^{-1}$), and E (233649.88 MHz, $\Delta$v =  +0.7 km s$^{-1}$) E, and (ii) 
CH$_3$CH$_2$CN(26$_{4,23}$ -- 25$_{4,22}$), at
233654.02 MHz ($\Delta$v =  --4.7 km s$^{-1}$), see Fig. \ref{fig:spectra}.
First contours and steps correspond to 3$\sigma$, and 5$\sigma$, respectively. The synthesised beam (drawn in the Left panel) is 0$\farcs$37 $\times$ 0$\farcs$32 (PA = 41$\degr$). Angular offsets refer to the coordinates of the continuum peak associated with the IRS5-N protostar: $\alpha_{\rm J2000}$ = 04$^{\rm h}$\,31$^{\rm m}$\,34$\fs$16, $\delta_{\rm J2000}$ = +18$\degr$\,08$\arcmin$\,04$\farcs$62. 
The blue- and red-shifted emission integrated over velocity intervals switched by the value reported in each panel with respect to the systemic velocity of the the systemic velocity of the N protostar \citep[+7.5 km s$^{-1}$][]{Bianchi2020}, see the magenta contours.
The 3$\sigma$ value of the map is 6 mJy km s$^{-1}$ beam$^{-1}$.}
 \label{fig:d2co63-channel}
\end{center}
\end{figure}

\section{The o-D$_2$CO(4$_{0,4}$ -- 3$_{0,3}$) channel map}
\label{sec:d2co-50K}

Figure \ref{fig:d2co63-channel} illustrates the kinematics within the inner region of the L1551 IRS5 N+S binary system, as traced by o-D$_2$CO emission in the 4$_{2,3}$–3$_{2,2}$ transition ($E_{\rm up}$ = 50 K). Notably, the o-D$_2$CO(4$_{2,3}$–3$_{2,2}$) emission observed in the HV Red and Blue Inner regions, associated with hot-corino chemistry \citep{Bianchi2020}, may be significantly affected by spectral contamination. Potential contributors include: (i) CH$_3$OCHO(19$_{12,7}$–18$_{12,6}$) A (233655.342 MHz, with a velocity offset of $\Delta$v = –-6.4 km s$^{-1}$) and E (233649.88 MHz, $\Delta$v = +0.7 km s$^{-1}$); and (ii) CH$_3$CH$_2$CN(26$_{4,23}$–25$_{4,22}$) at 233654.02 MHz ($\Delta$v = -–4.7 km s$^{-1}$), as shown in Fig. \ref{fig:spectra}.

\end{appendix}

\end{document}